\documentclass[conference,compsoc]{IEEEtran}
\usepackage{amsmath,amssymb,amsthm,mathtools}
\usepackage{enumitem,xcolor}
\usepackage{hyperref}
\usepackage{booktabs}
\usepackage{tabularx}
\usepackage{multirow}
\usepackage{algorithm}
\usepackage{algorithmic}
  \usepackage{tikz} 
\usepackage{subfiles}
\usepackage[caption=false,font=footnotesize,labelfont=sf,textfont=sf]{subfig}
   \usetikzlibrary{positioning,arrows.meta,calc,fit}
\newtheorem{theorem}{Theorem}
\newtheorem{lemma}{Lemma}

\newtheorem{proposition}{Proposition}

\theoremstyle{definition}
\newtheorem{definition}{Definition}

\theoremstyle{remark}

\newtheorem{condition}{Condition}

 \newcommand{\Orth}{\mathsf{Orth}}
\newcommand{\R}{\mathbb{R}}
\newcommand{\bits}{\{0,1\}}
\newcommand{\ideal}{\mathrm{ideal}}
\newcommand{\real}{\mathrm{real}}

\newcommand{\sgn}{\mathrm{sgn}}
\newcommand{\Normal}{\mathcal{N}}
\newcommand{\Od}{\mathcal{O}_{\mathsf{d}}}
\newcommand{\Os}{\mathcal{O}_{\mathsf{s}}}
\newcommand{\Enc}{\mathsf{Enc}}
\newcommand{\PRF}{\mathsf{PRF}}
\newcommand{\Dec}{\mathsf{Dec}}
\newcommand{\KeyGen}{\mathsf{KeyGen}}
\newcommand{\Lat}{\mathsf{Lat}}
\newcommand{\Smp}{\mathsf{Smp}}
\newcommand{\Det}{\mathsf{Det}}

\newcommand{\HN}{\mathsf{HN}}
\newcommand{\Adv}{\mathcal{A}}
\newcommand{\negl}{\mathsf{negl}}
\newcommand{\Hw}[1]{\mathsf{H}_{#1}}
\newcommand{\norm}[1]{\lVert #1\rVert_2}

\newcommand{\getsr}{\xleftarrow{\$}}
\newcommand{\Dstar}{D^{*}}

\newcommand{\Rec}{\mathsf{Rec}}
\newcommand{\rmax}{\arccos(1/\sqrt3)}

\newcommand{\Succ}{{\mathrm{Succ}}}
\newcommand{\dist}{\mathsf{dist}}

\newcommand{\algheader}[2]{\refstepcounter{algorithm}\label{#2}%
  \hrule height .8pt\kern2pt
  \noindent\textbf{Algorithm~\thealgorithm}\ #1\par
  \kern2pt\hrule\kern2pt}
\newcommand{\algend}{\kern2pt\hrule height .8pt}

\ifCLASSOPTIONcompsoc
  \usepackage[nocompress]{cite}
\else
  \usepackage{cite}
\fi

\ifCLASSINFOpdf
\else
\fi

\begin{document}
%
\title{
Towards Computational Robustness of Latent Diffusion Watermarking Against Removal Attacks with Adaptive Detector Access}

\author{\IEEEauthorblockN{De Zhang Lee}
\IEEEauthorblockA{School of Computing\\
National University of Singapore
}
\and 
\IEEEauthorblockN{Ee-Chien Chang}
\IEEEauthorblockA{School of Computing\\
National University of Singapore
}
}

\maketitle

\begin{abstract}  
A central security concern in watermarking AI-generated content is resistance to removal attacks. While progress has been made in protecting watermarks, defending against attackers who can adaptively query a detector remains challenging. We study latent-space watermarking for diffusion models, in which an attacker perturbs the watermarked latent representation. We formalize computational robustness against probabilistic polynomial-time (PPT) attackers with adaptive access to a detector oracle and a sampling oracle: no PPT attacker can remove the watermark using a perturbation within a prescribed bound, except with negligible probability, so that within this bound no attacker does better than white noise. Our main result identifies three conditions on a scheme that together suffice for computational robustness: a pseudorandom sampler, selective feedback suppression in the detector, and robustness against attackers with sampler access only. We then enhance an existing scheme that already satisfies the third condition to satisfy all three: the enhanced detector reconstructs the issued latent and bases its decision on the distance to it, thereby limiting the information revealed through detector queries. We prove that the enhanced scheme is computationally robust. Although the guarantee is asymptotic, the security parameter is tied to the latent-space dimension, which is large in practical diffusion models, e.g., 16,384 in Stable Diffusion (SD) 2.1. Empirical analysis on SD 2.1 shows that practical parameter choices are attainable, and black-box attacks that remove the baseline watermark at half the white-noise distortion gain no advantage against ours.

\end{abstract}


\IEEEpeerreviewmaketitle


\section{Introduction}

{
The widespread use of AI-generated content (AIGC) has increased the need for reliable provenance mechanisms. This need is reflected in regulatory initiatives such as the transparency obligations under the EU AI Act~\cite{euaiact}. Watermarking provides a means of identifying content generated by a particular model, but its effectiveness depends on whether the watermark survives deliberate removal attacks.

A promising approach to watermarking images generated by latent diffusion models (LDMs) is to embed the watermark in the initial latent, which is transformed into an image through diffusion. During detection, the image is inverted to estimate its initial latent, on which watermark detection is then performed. Recent schemes, including Gaussian Shading (GS) \cite{gs}  and watermarking based on pseudorandom error-correcting codes (PRC) \cite{prc}, have demonstrated strong robustness against a range of distortions while preserving generation quality.

Robustness against random perturbations and common image distortions, however, does not necessarily imply robustness against a knowledgeable attacker. An attacker who knows the watermarking algorithm may exploit its structure to remove the watermark with substantially less distortion than random noise. For example, in GS- and PRC-style schemes, changing the signs of latent coordinates with small magnitudes can flip encoded bits at low distortion cost \cite{ccs}. The challenge becomes greater when the attacker can adaptively query the detector and use its responses to refine subsequent perturbations.\footnote{In  adversarial machine learning literature, an ``adaptive attack'' sometimes refers to an attack tailored to a specific defense. Here, ``adaptive'' refers to the ability to choose oracle queries based on responses to previous queries.} Existing studies  have demonstrated successful removal with as few as 30 detector queries \cite{jiang2023wevade}.

Watermark detection can be viewed as binary classification, connecting removal attacks to the extensive literature on adversarial robustness. Despite substantial research, robustness against adaptive attackers remains challenging. Effective attacks can exploit access to classification decisions alone (e.g. \cite{chen2020hsja}), and defenses that withstand existing evaluations can fail against attacks tailored to their design \cite{tramer_adaptive}. Theoretical results further establish barriers to robustness against polynomial-time adversaries under specific distributional and metric assumptions \cite{mahloujifar2019can}.

In this paper, we study removal attacks by probabilistic polynomial-time (PPT) adversaries with adaptive access to both a sampling oracle and a detector oracle. The sampling oracle provides watermarked samples, while the detector oracle allows the adversary to determine if a given input is watermarked. The adversary knows the watermarking algorithms and public parameters but not the secret key. We formalize \textit{computational robustness} within a prescribed distortion budget. Under this notion, no PPT adversary can remove the watermark within this budget except with negligible probability.

Our main result identifies three sufficient conditions for computational robustness, namely a pseudorandom sampler, selective feedback suppression in the detector, and robustness against adversaries with access only to the sampler. Together, these conditions allow us to extend robustness guarantees from a setting without detector access to one with adaptive detector access. We instantiate this approach by enhancing the boundary-hiding (BH) scheme \cite{ccs}, which provides robustness against computationally bounded adversaries with access to watermarked samples.

The central idea is to suppress information revealed through detector responses. An adaptive attacker can use informative responses to learn about the detection boundary and identify perturbation directions that facilitate watermark removal, as~\cite{detattack} shows for the BH scheme.  Our detector deliberately returns ``unwatermarked'' on selected queries, suppressing feedback that could otherwise assist this search. We implement this suppression through a detection rule based on the distance to a recovered watermarking codeword. We prove that the resulting scheme is computationally robust, with the security parameter tied to the latent-space dimension.

To implement this detection rule, the detector must recover the issued codeword. In GS- and PRC-style schemes, decoding operates on the sign pattern, so the codeword it returns need not be the one closest to the input in latent space~\cite{ccs}. We develop a mechanism that addresses this: the detector verifies each decoded candidate against the input and, when a candidate fails, discards it and decodes again. We prove that, under a condition on the suppression threshold (Section~\ref{sec:construction}), this mechanism recovers the issued codeword from any input within this threshold, except with negligible probability. The idea is not tied to our distance measure. We expect that the same verify-and-retry step can be adapted to the Hamming space in which GS and PRC decode, and it could be of independent interest for future work. 

Because our guarantee is asymptotic, we evaluate the construction empirically to assess whether practical parameter choices are attainable. Our experiments use Stable Diffusion (SD) 2.1 at a resolution of $512 \times 512$, corresponding to a latent dimension of $16{,}384$. We evaluate random perturbations, regeneration attacks, and adaptive removal attacks. The results show that the evaluated black-box attacks do not outperform white noise against our enhanced scheme. Although our experiments focus on SD 2.1, our analysis suggests that security improves with latent-space dimension under comparable parameter settings. As newer latent diffusion models use larger latent spaces, we expect the proposed scheme to provide stronger security on them.

Following prior work on latent-based watermarks (see for example  ~\cite{gs,prc,ccs,muller2025}), our formal guarantee applies to distortion in the  latent space. Small pixel-space perturbations can induce large latent changes, so this guarantee does not directly extend to pixel-domain attacks. Although our method is not specifically designed for such attacks, our pixel-domain experiments indicate that it remains effective in constraining the evaluated adaptive attackers. Extending the analysis to obtain provable guarantees against pixel-domain attacks is an interesting direction for future work.

}

\medskip
\noindent\textbf{Contributions.}
\begin{enumerate}
\item {Computational robustness} for latent-based watermarking: a radius within which
no PPT adversary, whatever its strategy, outperforms white noise
(Section~\ref{sec:threat}).
\item Three conditions on a scheme (pseudorandom sampler, selective feedback suppression, robustness
under sampler access) that together imply computational robustness under adaptive
detector access. The third is the guarantee of~\cite{ccs}, so the theorem upgrades
sampler-only robustness to detector-access robustness (Section~\ref{sec:analysis}).
\item A construction satisfying the three conditions (Section~\ref{sec:construction}), obtained by enhancing an existing scheme (BH), which is secure against sampler-only adversaries.
\item An evaluation on Stable Diffusion~2.1. Black-box attacks with detector
access remove the baseline watermark at about half the white-noise angle but
gain no advantage against ours. The price of this robustness is a small loss
in detection under common transformations and default-strength
regeneration~\cite{regen}, and a larger one under heavy regeneration. An
adaptive pixel-space attack~\cite{jiang2023wevade}, outside our threat model,
evades only by moving the latent beyond the suppression threshold
(Section~\ref{sec:eval}).
\end{enumerate}
\section{Background}

\subsection{Latent Diffusion Models}

A latent diffusion model (LDM), such as Stable Diffusion~\cite{rombach2021highresolution}, generates an image by iteratively denoising~\cite{ddpm,ddim} a random starting point in the latent space of a variational autoencoder (VAE)~\cite{vae}, conditioned on a text embedding (e.g.\ from CLIP~\cite{clip}), and then decoding the result to pixels.

We write the LDM as the function $L_m:\mathcal E\times\mathcal X\to\mathcal I$, where $m$ denotes the model parameters, $e\in\mathcal E$ is the text embedding, and $s\in\mathcal X$ is the starting point, sampled from a distribution $\Dstar$. The output $L_m(e,s)\in\mathcal I$ is the generated image. In Stable Diffusion, $\Dstar=\Normal(0,I_d)$ and $\mathcal X=\R^d$, with $d=4\times64\times64=16{,}384$ for SD2.1. LDMs also admit an approximate inverse $L_m^{-1}:\mathcal I\times\mathcal E\to\mathcal X$, which, given an image $I=L_m(e,s)$, returns an estimate $\hat s=L_m^{-1}(I,e)$ of the starting point. Recent work~\cite{cosda,roar} shows that $\hat s$ can be recovered with small error even when the exact $e$ is unknown.

\subsection{Latent-Based Watermarking}\label{subsubsec:undetectability}

Latent-based watermarking~\cite{prc,gs,treering} uses the randomness of the starting point: instead of $s\sim\Dstar$, the provider samples $s\sim D_k$, a watermarked distribution keyed by a secret $k$. To decide whether an image $I$ is watermarked, the detector inverts it, $\hat s=L_m^{-1}(I,e_*)$, and runs detection on $\hat s$. The true condition is unknown in practice, so typically $e_*=\emptyset$ (the null prompt), with empirical evidence~\cite{cosda,roar} that $\hat s$ is still close to $s$. A scheme is \emph{computationally undetectable} if $D_k$ is computationally indistinguishable from $\Dstar$; since $L_m$ is public and efficiently computable, the same then holds for generated images.

In the context of this paper, an object in $\mathcal X$ is a latent point and it can be a starting point of LDM. Following prior work, we state our guarantee in latent space. The undetectability of the PRC watermark~\cite{prc} and the performance-losslessness of Gaussian Shading~\cite{gs} are both proved for the distribution of starting latents; the removal guarantee of~\cite{ccs} and the removal and forgery attacks of~\cite{muller2025} are likewise stated in latent space.

\subsection{Pseudorandom Error-Correcting Codes}\label{subsection:prc_code}
Pseudorandom error-correcting codes (PRCs)~\cite{CG24} are the cryptographic primitive behind several undetectable watermarks. A PRC consists of a key generator $\mathsf{PRC.KeyGen}$, an encoder $\Enc$ and a decoder $\Dec$.

\subsubsection*{Encoder}
The encoder $\Enc:\mathcal K\times\bits^{\ell}\to\bits^{d}$ is a randomized algorithm that maps a key $k$ and an $\ell$-bit message $m$ to a $d$-bit codeword. Its outputs are pseudorandom. We write $\Enc(k,m;\varrho)$ for the deterministic encoder run with coins (random seed) $\varrho$.

\subsubsection*{Decoder}
The decoder $\Dec:\mathcal K\times\bits^{d}\to\bits^{\ell}\cup\{\bot\}$ is a deterministic algorithm, which maps a key and a $d$-bit string to a message, or to $\bot$ if decoding fails. The code is \emph{error-correcting}: there is a decoding radius $\tau d$, $\tau<\tfrac12$, determined by the parameters of the scheme, such that for $c=\Enc(k,m)$ and any $\hat c$ computed from $c$ without knowledge of $k$,
$
d_H(c,\hat c)\le\tau d\ \Longrightarrow\ \Dec(k,\hat c)=m
$
except with negligible probability, where $d_H$ is the Hamming distance.

\subsubsection*{Ideal PRCs}
The properties above are stated separately, and pseudorandomness in particular only concerns an adversary that sees codewords. The notion of an \emph{ideal} PRC~\cite{AACDG25} combines them into a single requirement that also covers an adversary with access to the decoder. The ideal functionality keeps a table $\cal T$ of issued pairs, initially empty:
\begin{itemize}
    \item $\Enc^*(m)$: draw a fresh uniformly random $c\in\bits^d$, add $(m,c)$ to $\cal T$, and return $c$;
    \item $\Dec^*(\hat c)$: if some $(m,c)\in \cal T$ satisfies $d_H(c,\hat c)\le\tau d$, return the $m$ of the closest such $c$; otherwise return $\bot$.
\end{itemize}
Thus codewords are truly random, strings close to an issued codeword decode to its message, and every other string decodes to $\bot$. As is standard for primitives defined by an ideal functionality, we assume that the PRC we use is computationally indistinguishable from it. That is, for every PPT $\Adv$ with adaptive oracle access to both algorithms,
\[
\big|\Pr[\Adv^{\Enc(k,\cdot),\,\Dec(k,\cdot)}=1]-\Pr[\Adv^{\Enc^*,\,\Dec^*}=1]\big|\le\negl(\lambda).
\]

\subsubsection{The PRC Watermark~\cite{prc}}
The PRC watermark builds a latent-based scheme on top of a PRC, with $\Dstar=\Normal(0,I_d)$. Given a key $k$ and a message $m$, it samples from $D_k$ as follows:
\begin{enumerate}
    \item Draw $z\sim\Normal(0,I_d)$ and compute the codeword $c=\Enc(k,m)$.
    \item Set $x_i=|z_i|$ if $c_i=1$ and $x_i=-|z_i|$ if $c_i=0$, for $i=1,\dots,d$.
    \item Output $x$.
\end{enumerate}
Since the signs of a Gaussian are uniform, $D_k$ is computationally indistinguishable from $\Normal(0,I_d)$.
To detect the watermark in a latent $s$:
\begin{enumerate}
    \item Read off the sign pattern $c$, with $c_i=\mathbf 1[s_i\ge0]$.
    \item Decode $\hat m=\Dec(k,c)$.
    \item Declare $s$ watermarked if and only if $\hat m\ne\bot$.
\end{enumerate}

\subsection{Boundary Hiding Defense against Removal Attacks}\label{subsec:ccs}

Undetectability does not imply resistance to removal~\cite{ccs}. Any watermark can be removed by adding enough white noise, so robustness against removal is relative: a watermark is robust if no PPT adversary can remove it with less distortion than white noise requires.

The PRC detector reads only the signs of the latent, so its decision boundary is the set of latents whose sign pattern is at Hamming distance $\tau d$ from the codeword. An adversary who knows this removes the watermark cheaply~\cite{ccs}, by flipping the signs of the $\tau d$ smallest-magnitude coordinates.

To hide this boundary, \cite{ccs} applies a secret transform $A$, a uniformly random orthonormal matrix, to the latent: the sampler outputs $xA$ for $x\sim D_k$, and the detector applies $A^{\top}$ before reading the signs. Since watermarked samples reveal nothing about $A$, any perturbation chosen without knowledge of $A$ affects the latent exactly as white noise of the same magnitude would, so no PPT adversary with sampler access does better than white noise~\cite[Theorem~3]{ccs}.

This guarantee assumes the adversary sees only watermarked samples. If it can also query the detector, \cite{detattack} shows that it can recover the secret $A$. Closing this gap is the subject of this paper.

\section{Problem Formulation}\label{sec:threat}
 \subsection{Watermarking Scheme}
 

Let us describe a watermarking scheme over a metric space $(\mathcal X,\dist)$ with $\mathcal X=\R^d$ and distance function $\dist: {\cal X \times  X} \rightarrow \mathbb{R}_{\geq 0}$. The scheme has key space $\mathcal K$ and security parameter $\lambda$, and consists of algorithms $(\KeyGen,\mathsf{Sample},\mathsf{Detect})$:   
\begin{enumerate}
\item $\mathsf{KeyGen}:\lambda\to\mathcal K$: For a security parameter $\lambda$, outputs a secret key $k$.
\item $\mathsf{Sample}:\mathcal K\times\bits^{\ell_s}\to\mathcal X$: On input a key and a seed $q\in\bits^{\ell_s}$, deterministically outputs a \emph{watermarking codeword}, for brevity simply a codeword.  

\item $\mathsf{Detect}:\mathcal K\times\mathcal X\to\{1,\bot\}$: on an input object and key, outputs $1$ (watermarked) or $\bot$ (non-watermarked). 
\end{enumerate}
Throughout, $d=d(\lambda)$ and $\ell_s=\ell_s(\lambda)$ are polynomially bounded in $\lambda$, with $d\ge\lambda$.
For convenience, write $\Smp_k(\cdot)$ for $\mathsf{Sample}(k, \cdot)$ and $\Det_k(\cdot)$ for $\mathsf{Detect}(k,\cdot)$.


\textbf{Finite precision. }
The scheme is stated over $\mathbb R^d$ with exact arithmetic, whereas actual implementation is on a Turing machine with finite precision $p$. We take $p \in  \mathrm{poly}(\lambda)$, so
that an object in $\mathcal X$ is a $\mathrm{poly}(\lambda)$-bit string, all algorithms and
adversaries are Turing machines over bit strings, and PPT is defined as usual rather than in
a real-number model of computation~\cite{blum1989}. Thus, the loss of precision is factored into the $\mathrm{negl}(\lambda)$ terms of our bounds. This is the same treatment used in
lattice-based cryptography, where LWE is defined with a continuous Gaussian error and then
discretised~\cite{regev2009}, continuous LWE is stated over $\mathbb R^d$~\cite{bruna2021clwe},
and the precision of Gaussian sampling is analysed explicitly~\cite{ducas2012lazy}.
\subsection{Adversary's Goal and Capabilities}

The adversary is a probabilistic polynomial-time (PPT) algorithm that does not know the provider's secret $k$, but has query access to the sampling oracle $\Os(k)$, which draws a fresh seed $q\getsr\bits^{\ell_s}$ and returns $\Smp_k(q)$, and the detection oracle $\Od(k, \cdot)$. When the context is clear, for convenience, we take $\Os$ and $\Od(\cdot)$ to denote $\Os(k)$ and $\Od(k, \cdot)$ respectively, i.e. the key is subsumed. 
The adversary never sees or chooses the seed. Given a watermarked object $s_w\sim D_k$, its goal is to remove the watermark within a distortion budget $T$, i.e. construct a $\delta$ with $\dist(s_w,s_w+\delta)\le T$ and $\Od(s_w+\delta)=\bot$. It may query both oracles adaptively, on any input of its choice. The adversary's capability is formally described via the game in Section \ref{subsubsection:removal_game}. 

\subsubsection{The removal game} \label{subsubsection:removal_game}


The following game $\mathsf{Removal}_{\Adv^{\mathcal O}}(\lambda,T)$
formulates the adversary's capabilities and goal, where the superscript
$\mathcal O\subseteq\{\Os,\Od\}$ lists the oracles $\Adv$ may query.
\begin{enumerate}[leftmargin=1.6em,itemsep=2pt,topsep=3pt]
\item $k\gets\mathsf{KeyGen}(\lambda)$;  This key is used by both $\Os$ and $\Od$.
\item $s_w \gets \Os$.
\item $\delta \gets \Adv^{\mathcal O}(s_w)$, where $\Adv$ queries its
      oracles in $\mathcal{O}$

\end{enumerate}
\mbox{}\\
We say that
$\Adv^{\mathcal{O}}$ \emph{wins} if $\Succ(\Adv^{\mathcal O},\lambda,T)=1$, where
\[
    \resizebox{\linewidth}{!}{$
    \Succ(\Adv^{\mathcal O},\lambda,T)=\mathbf 1\big[\dist(s_w,s_w+\delta)\le T\big]\cdot\mathbf 1\big[\Det_k(s_w+\delta)=\bot\big],
    $}
\]
i.e.\ $\Adv^{\mathcal O}$ found a perturbation within budget that the detector no longer accepts.  For convenience, when the context is clear, we take $\Adv^{\Os, \Od}$ to denote $\Adv^{\{\Os,\Od\}}$. 
Our results concern $\Adv^{\Os,\Od}$, which has access to both oracles, with no restriction on how it queries them.
This strictly generalizes the threat model of~\cite{ccs}, whose
adversary $\Adv^{\Os}$ has sampler access only.

\subsubsection{Security goal}
Removal with sample access but no detector access was studied in~\cite{ccs}, which shows that no PPT adversary has an advantage over white noise against a PRC watermark hidden by a secret transformation. Our goal is to show that detector access does not change this guarantee. We capture this goal by the following notion.

\begin{definition}[Computational robustness]\label{def:comp-robust}
A watermarking scheme $(\KeyGen,\mathsf{Sample},\mathsf{Detect})$ is \emph{computationally robust up to radius $\rho$ against adversaries with oracles $\mathcal O$}, w.r.t.\ $\dist$, if for every PPT adversary $\Adv^{\mathcal O}$ and every budget $T\le\rho$,
\[
\Pr\big[\Succ(\Adv^{\mathcal O},\lambda,T)=1\big]\le\negl(\lambda).
\]
\end{definition}


\subsection{Summary of Notations}
For convenience, a summary of notations (including those appearing later) is provided in Table \ref{tab:notation}.  
\begin{table}[t]
\centering
\caption{Notation.}
\label{tab:notation}
\footnotesize
\setlength{\tabcolsep}{4pt}
\begin{tabularx}{\columnwidth}{@{}lX@{}}
\toprule
\textbf{Symbol} & \textbf{Meaning} \\
\midrule
$\lambda$, $\negl(\lambda)$ & security parameter; negligible function \\
$d$ & latent dimension ($16{,}384$ for SD2.1) \\
$\dist(x,y)$ & angle between $x,y\in\R^d$ \\
$d_H$ & Hamming distance \\
$\sgn(x)$ & sign pattern of $x$ \\
$\Dstar$, $D_k$ & unwatermarked $\Normal(0,I_d)$ and watermarked distribution \\
$k=(k_1, k_2, k_3)$ & secret key: PRC key, PRF key, coins of the transform \\
$A=\Orth(d;k_3)$ & secret Haar-distributed orthonormal transform \\
$\Smp_k$ & sampler \\
$\Det_k$, $\Det^{*}_k$ & detector with one decode; with a second decode \\
$\Enc$, $\Dec$, $\tau d$ & PRC encoder, decoder, decoding radius \\
$\sigma$, $c$, $\ell_s$ & seed, codeword, seed length \\
$\Lat(\sigma,c)$ & latent with signs $c$ and magnitudes $\HN(\sigma)$ \\
$r$ & suppression threshold of the detector \\
$\Os$, $\Od$ & sampling and detection oracles \\
$\Hw0$, $\Hw1$, $\Hw2$ & ideal, mixed and real worlds \\
$\mathcal L$ & objects issued by the sampler \\
$s_w$, $\delta$, $T$ & target, perturbation, angular budget \\
$\Succ(\Adv,\lambda,T)$ & removal success of adversary $\Adv$ \\
\bottomrule
\end{tabularx}
\end{table}

\section{Lifting security against $\Adv^{\Os }$ to $\Adv^{\Os, \Od}$}\label{sec:analysis}

Existing defenses (e.g.~\cite{ccs}) are secure against adversaries $\Adv^{\Os}$,
which have access to the sampler only. We give two further conditions under
which this security lifts to adversaries $\Adv^{\Os,\Od}$, which also have access
to the detector, whatever their strategy. Together with sampler-only security
itself, this makes the three conditions of Section~\ref{subsection:conditions}.

Section~\ref{subsection:conditions} states the conditions and the theorem.
Sections~\ref{subsection:ideal_world}--\ref{subsection:main_proof} prove it by
showing that the real world is indistinguishable from an ideal world in which
removal is impossible. Section~\ref{sec:construction} then modifies a known
scheme that is secure against $\Adv^{\Os}$ so that it meets the conditions.

\subsection{The Three Conditions} \label{subsection:conditions}


Fix a \emph{suppression threshold} $r>0$. Throughout, the unwatermarked distribution is the
multivariate Gaussian $\Normal(0,I_d)$, and $\mathcal L$ denotes the objects
issued so far by the sampling oracle $\Os$. Consider a watermarking scheme
$(\KeyGen,\mathsf{Sample},\mathsf{Detect})$ that meets the following three
conditions:



\begin{condition}[Pseudorandom sampler]\label{cond:pseudorandom}
Issued objects are indistinguishable from fresh Gaussian samples: for every PPT
distinguisher $\mathcal D$,
\[
\big|\Pr[\mathcal D^{\Os}=1]-\Pr[\mathcal D^{\Normal(0,I_d)}=1]\big|\le\negl(\lambda),
\]
where $\mathcal D^{\Normal(0,I_d)}$ has access to an oracle that returns a fresh
independent sample of $\Normal(0,I_d)$ on each query.
\end{condition}

\begin{condition}[Selective feedback suppression]\label{cond:feedback_suppression}
The detector declines every input that is far from all issued objects: for every
PPT algorithm $\Adv^{\Os}$ that outputs an object $x'$,
\[
\Pr\big[\Det_k(x')=1\,\wedge\,\forall x\in\mathcal L:\dist(x,x')>r\big]\le\negl(\lambda).
\]
\end{condition}

\begin{condition}[Robustness under sampler access]\label{cond:robust}
The scheme is computationally robust up to radius $r$
(Definition~\ref{def:comp-robust}) against adversaries with access to the
sampler only: for every PPT adversary $\Adv^{\Os}$ and every budget $T\le r$,
\[
\Pr\big[\Succ(\Adv^{\Os},\lambda,T)=1\big]\le\negl(\lambda).
\]
This is the guarantee of~\cite{ccs}.
\end{condition}


Our main result is that Conditions 1--3 suffice for computational
robustness against an adversary with access to both $\Os$ and $\Od$. 

\begin{theorem}[Computational robustness]\label{theorem:main}
Suppose a scheme satisfies
Conditions~\ref{cond:pseudorandom}--\ref{cond:robust} for a suppression threshold $r$. Then it
is computationally robust up to radius $r$
(Definition~\ref{def:comp-robust}): for every PPT adversary $\Adv^{\Os,\Od}$ and
every budget $T\le r$,
\[
\Pr\big[\Succ(\Adv^{\Os,\Od},\lambda,T)=1\big]\le\negl(\lambda).
\]
\end{theorem}



The rest of this section proves Theorem~\ref{theorem:main}. 
Section~\ref{sec:construction} gives a construction satisfying the three
conditions.


\begin{figure}
\centering
\begin{tikzpicture}[
  world/.style={draw,rounded corners=2pt,align=center,inner sep=2pt,minimum width=1.75cm,minimum height=1.35cm,font=\footnotesize},
  hop/.style={-{Latex[length=1.8mm]},thick},
  lab/.style={font=\scriptsize,align=center}]
\node[world] (h0) {$\Hw0$ (ideal)\\[3pt]\colorbox{white}{$\Os^{\ideal}$}\\[2pt]\colorbox{white}{$\Od^{\ideal}$}};
\node[world,right=1.15cm of h0] (h1) {$\Hw1$\\[3pt]\colorbox{orange!25}{$\Os^{\real}$}\\[2pt]\colorbox{white}{$\Od^{\ideal}$}};
\node[world,right=1.15cm of h1] (h2) {$\Hw2$ (real)\\[3pt]\colorbox{white}{$\Os^{\real}$}\\[2pt]\colorbox{orange!25}{$\Od^{\real}$}};
\draw[hop] (h0) -- node[lab,above]{swap\\sampler} (h1);
\draw[hop] (h1) -- node[lab,above]{swap\\detector} (h2);
\node[lab,below=1pt of $(h0.east)!0.5!(h1.west)$,yshift=-2pt] {Lem.~\ref{lem:h1h0}\\Cond.~\ref{cond:pseudorandom}};
\node[lab,below=1pt of $(h1.east)!0.5!(h2.west)$,yshift=-2pt] {Lem.~\ref{lem:h2h1}\\Cond.~\ref{cond:feedback_suppression},~\ref{cond:robust}};
\node[lab,below=4pt of h0] {secure by\\definition};
\node[lab,below=4pt of h1] {$\approx_c\Hw0$};
\node[lab,below=4pt of h2] {$\approx_c\Hw1$,\\hence secure};
\end{tikzpicture}
\caption{Roadmap of the security analysis. Each step/world replaces one oracle (highlighted) and uses the conditions shown. Security holds by definition in $\Hw0$ and is carried to the real world $\Hw2$.}
\label{fig:security_analysis_roadmap}
\end{figure}
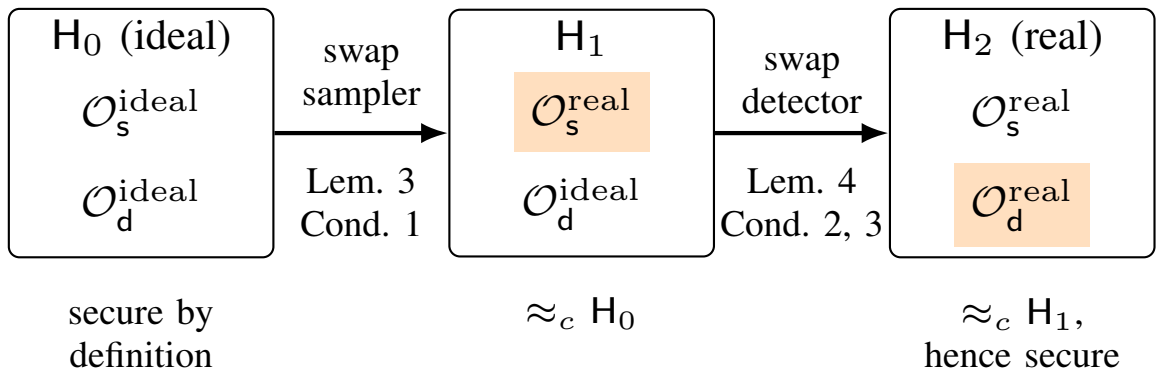

\subsection{Proof overview: Ideal and Real Worlds}\label{subsection:ideal_world}

We prove Theorem~\ref{theorem:main} by a hybrid argument between an ideal
world, in which no key exists and computational robustness holds by
construction, and the real world, in which both oracles are the keyed
algorithms of the scheme. The hybrid replaces one oracle at a time, which shows
where each condition is used (Figure~\ref{fig:security_analysis_roadmap}).

Throughout, $\mathcal L$ denotes the list of objects issued so far by the
sampling oracle of the world under consideration. 

\subsubsection{Ideal world}
The ideal world describes the role of an ideal functionality: the sampler returns
truly random objects, and the detector is a lookup among the objects issued.
\begin{itemize}
    \item $\Os^{\ideal}$: sample $x\sim\Dstar$, append $x$ to $\mathcal L$, and output $x$.
    \item $\Od^{\ideal}(x')$: output $1$ if $\dist(x,x')\le r$ for some $x\in\mathcal L$, and $\bot$ otherwise.
\end{itemize}

\subsubsection{Real world}\label{subsection:real_world}
The real world algorithms are the actual keyed algorithms of the scheme.
\begin{itemize}
    \item $\Os^{\real}$: draw a fresh seed $q\getsr\bits^{\ell_s}$, compute $x=\Smp_k(q)$, append $x$ to $\mathcal L$, and output $x$.
    \item $\Od^{\real}(x')$: output $\Det_k(x')$.
\end{itemize}

\subsubsection*{Hybrids and the Adversary's View}
We consider three worlds, which differ only in the oracles given to the
adversary. See Figure \ref{fig:security_analysis_roadmap} for a summary.
\begin{itemize}
    \item $\Hw0$ (ideal): $\Os^{\ideal}$ and $\Od^{\ideal}$;
    \item $\Hw1$: $\Os^{\real}$ and $\Od^{\ideal}$, so the lookup is over objects issued by the real sampler;
    \item $\Hw2$ (real): $\Os^{\real}$ and $\Od^{\real}$.
\end{itemize}
We write $\Adv^{\Hw i}$ for the execution of $\Adv$ with the oracles of $\Hw i$,
and $\Adv^{\Hw i}=1$ for the event that it outputs $1$. We first prove
robustness in $\Hw0$, where it holds unconditionally, and then show that
consecutive worlds are computationally indistinguishable, so that robustness
carries over to $\Hw2$.

\subsection{Security in the Ideal World $\Hw0$}

In $\Hw0$ no key exists: samples are independent draws from $\Dstar$, and the detector
is a lookup over previously issued objects $\mathcal L$. Security in this world is
therefore information-theoretic. We show that the ideal detector gives the
adversary nothing it does not already have (Lemma~\ref{lem:sim-ideal}), and that
no adversary, even an unbounded one, wins the removal game
(Lemma~\ref{lem:rem-ideal}).

\begin{lemma}[Detector access gives no additional information in $\Hw0$]\label{lem:sim-ideal}
For every adversary $\Adv$ with oracles $(\Os^{\ideal},\Od^{\ideal})$ there is an
adversary $\mathcal B$ with oracle $\Os^{\ideal}$ alone whose output distribution
is identical to that of $\Adv$.
\end{lemma}
\begin{proof}
$\Od^{\ideal}(x)$ is a deterministic function of $x$ and $\mathcal L$. Since $\cal L$ consists of samples from the truly random oracle $\Os^\ideal$, $\cal B$ perfectly simulates $\Od^\ideal$ by recording all outputs of $\Os^\ideal$.
\end{proof}

\begin{lemma}[Removal in $\Hw0$]\label{lem:rem-ideal}
For every (unbounded) adversary $\Adv$ and every budget $T\le r$, in the removal game played in $\Hw0$, $\Pr[\Succ(\Adv,\lambda,T)=1]=0$.
\end{lemma}
\begin{proof}
Let $x\in\mathcal L$ be the target, and let $x'$ be the adversary's output, with $\dist(x,x')\le T\le r$. Then $\Od^{\ideal}(x')=1$ by construction, so the adversary never win. 
\end{proof}


\subsection{From $\Hw0$ to $\Hw1$: Replacing the Sampler}

$\Hw1$ differs from $\Hw0$ only in the sampler: $\Os^{\real}$ replaces $\Os^{\ideal}$, while both worlds use the ideal detector. By
Condition~\ref{cond:pseudorandom}, Lemma \ref{lem:h1h0} shows the two worlds are computationally
indistinguishable.

\begin{lemma}[$\Hw1\stackrel{c}{\approx}\Hw0$]\label{lem:h1h0}
For every PPT adversary $\Adv$,
\[
\big|\Pr[\Adv^{\Hw1}=1]-\Pr[\Adv^{\Hw0}=1]\big|\le\negl(\lambda).
\]
\end{lemma}
\begin{proof}
We build a PPT distinguisher $\mathcal D$ against
Condition~\ref{cond:pseudorandom} from $\Adv$. $\mathcal D$ has access to a
sampling oracle $S$, which is either $\Os^{\real}$ or $\Os^{\ideal}$, i.e.\ the
sampler of the scheme or the oracle returning fresh samples of $\Dstar$.
$\mathcal D$ runs $\Adv$ and keeps a list $\mathcal L$ of the answers of $S$.
When $\Adv$ makes a sampling query, $\mathcal D$ queries $S$, appends the answer
to $\mathcal L$, and returns it. When $\Adv$ makes a detection query $x'$,
$\mathcal D$ answers $1$ if $\dist(x,x')\le r$ for some $x\in\mathcal L$ and
$\bot$ otherwise, which is exactly $\Od^{\ideal}(x')$. When $\Adv$ halts with
output $b'$, $\mathcal D$ outputs $b'$.

If $S=\Os^{\ideal}$, the view of $\Adv$ is exactly its view in $\Hw0$; if
$S=\Os^{\real}$, it is exactly its view in $\Hw1$. Hence $\mathcal D$
distinguishes the two samplers with advantage
$|\Pr[\Adv^{\Hw1}=1]-\Pr[\Adv^{\Hw0}=1]|$, which is negligible by
Condition~\ref{cond:pseudorandom}.
\end{proof}
\subsection{From $\Hw1$ to $\Hw2$: Replacing the Detector}

$\Hw2$ replaces the ideal detector of $\Hw1$ by $\Od^{\real}=\Det_k$. Call a
detection query $x'$ \emph{bad} if $\Od^{\ideal}(x')\neq \Od^\real (x')$, i.e.\ $x'$
is farther than $r$ from every issued object but $\Det_k$ accepts it, or within
$r$ of one but $\Det_k$ declines it. The two worlds behave identically until the
first bad query, and Conditions~\ref{cond:feedback_suppression}
and~\ref{cond:robust} make a bad query unlikely, because in $\Hw1$ the
adversary's queries can be produced by a sampler-only algorithm.

\begin{lemma}[$\Hw2\stackrel{c}{\approx}\Hw1$]\label{lem:h2h1}
For every PPT adversary $\Adv$,
\[
\big|\Pr[\Adv^{\Hw2}=1]-\Pr[\Adv^{\Hw1}=1]\big|\le\negl(\lambda).
\]
\end{lemma}
\begin{proof}
Run $\Hw1$ and $\Hw2$ on the same key $k$, sampler seeds and adversary coins. As
long as no bad query has been made, every detection query receives the same
answer in both worlds, so the two executions are identical up to the first bad
query. Let $\mathsf{Bad}$ be the event that $\Adv$ makes a bad query in $\Hw1$.
Then
\[
\big|\Pr[\Adv^{\Hw2}=1]-\Pr[\Adv^{\Hw1}=1]\big|\le\Pr[\mathsf{Bad}].
\]

It remains to bound $\Pr[\mathsf{Bad}]$. Let $q=\mathrm{poly}(\lambda)$ bound the
number of detection queries of $\Adv$. For $i\in\{1,\dots,q\}$, let
$\mathsf{Bad}_i$ be the event that, in $\Hw1$, $\Adv$ makes at least $i$
detection queries and its $i$-th query $x'_i$ is bad, so that
$\mathsf{Bad}=\bigcup_{i}\mathsf{Bad}_i$.

Consider the algorithm $\mathcal B$ that picks $i\getsr\{1,\dots,q\}$ and runs
$\Adv$, answering its sampling queries with $\Os$ and its detection queries by
the lookup in the list $\mathcal L$ of objects that $\Os$ has returned, as in
Lemma~\ref{lem:sim-ideal}. $\mathcal B$ halts when $\Adv$ makes its $i$-th
detection query and outputs it; if $\Adv$ halts earlier, $\mathcal B$ outputs
an arbitrary object. $\mathcal B$ only require $\Os$, since it uses neither $k$ nor
the detector. Let $x^*$ be its output and let
\begin{align*}
E_2&:\ \Det_k(x^*)=1\,\wedge\,\forall x\in\mathcal L:\dist(x,x^*)>r,\\
E_3&:\ \Det_k(x^*)=\bot\,\wedge\,\exists x\in\mathcal L:\dist(x,x^*)\le r.
\end{align*}
We have $\Pr[E_2]\le\negl(\lambda)$ by Condition~\ref{cond:feedback_suppression}.
For $E_3$, let $q_s$ bound the number of sampling queries of $\mathcal B$, and
consider the removal-game adversary that picks $j\getsr\{1,\dots,q_s\}$, runs
$\mathcal B$ with its $j$-th sampling query answered by the target $s_w$ and the
others by $\Os$, and outputs $\delta=x^*-s_w$. The target is distributed as a
fresh output of $\Os$, so the simulation is perfect, and when $E_3$ occurs the
$j$-th issued object is within $r$ of $x^*$ with probability at least $1/q_s$,
in which case the adversary wins with budget $r$. Hence
$\Pr[E_3]\le q_s\cdot\negl(\lambda)$ by Condition~\ref{cond:robust}, and
$\Pr[E_2\vee E_3]\le\negl(\lambda)$.

The index $i$ is independent of the execution of $\Adv$, and up to the $i$-th
detection query $\mathcal B$ simulates $\Hw1$ perfectly, with the same list
$\mathcal L$. Hence, conditioned on the choice of $i$, the event
$\mathsf{Bad}_i$ occurs with the same probability as in $\Hw1$, and when it
occurs, $x^*=x'_i$ and $E_2\vee E_3$ holds by the definition of a bad query.
Therefore
\[
\frac1q\sum_{i=1}^{q}\Pr[\mathsf{Bad}_i]\le\Pr[E_2\vee E_3]\le\negl(\lambda),
\]
and by a union bound
$\Pr[\mathsf{Bad}]\le\sum_{i=1}^{q}\Pr[\mathsf{Bad}_i]\le q\cdot\negl(\lambda)=\negl(\lambda)$.
\end{proof}

\subsection{Proof of Theorem~\ref{theorem:main}} \label{subsection:main_proof}

The three worlds are indistinguishable to any PPT adversary
(Lemma~\ref{lemma:main}), and removal is impossible in the ideal world
(Lemma~\ref{lem:rem-ideal}). Hence removal succeeds in the real world only with
negligible probability.

\begin{lemma}[$\Hw0\stackrel{c}{\approx}\Hw1\stackrel{c}{\approx}\Hw2$]\label{lemma:main}
If Conditions~\ref{cond:pseudorandom}--\ref{cond:robust} hold, then for every
PPT adversary $\Adv$ and all $i,j\in\{0,1,2\}$,
\[
\big|\Pr[\Adv^{\Hw i}=1]-\Pr[\Adv^{\Hw j}=1]\big|\le\negl(\lambda).
\]
\end{lemma}
\begin{proof}
Apply the triangle inequality to Lemmas~\ref{lem:h1h0} and~\ref{lem:h2h1}.
\end{proof}

\begin{proof}[Proof of Theorem~\ref{theorem:main}]
$\Succ$ is efficiently computable inside the game: let $\Adv'$ run $\Adv$
(treating the target as one more sampling query), then submit its output
$s_w+\delta$ to $\Od$ and output $1$ iff $\dist(s_w,s_w+\delta)\le T$ and the
answer is $\bot$. Then
$\Pr[\Adv'^{\Hw i}=1]=\Pr[\Succ(\Adv,\lambda,T)=1\text{ in }\Hw i]$ for each $i$,
where ``in $\Hw i$'' means that the verdict is given by the detection oracle of
$\Hw i$, and $\Adv'$ is PPT. By Lemma~\ref{lem:rem-ideal},
$\Pr[\Succ(\Adv,\lambda,T)=1\text{ in }\Hw0]=0$ for $T\le r$, so by
Lemma~\ref{lemma:main},
$\Pr[\Succ(\Adv,\lambda,T)=1\text{ in }\Hw2]\le\negl(\lambda)$.
\end{proof}

\section{Construction}\label{sec:construction}


We start from a scheme that is secure against a sampler-only adversary~\cite{ccs}. Its detector leaks through its verdicts because it decides in Hamming distance on the sign pattern, without knowing which latent was issued. We suppress this leak by making the issued latent reconstructible: a random seed is carried in the PRC payload and determines the rest of the latent, so the detector can decode the seed, reconstruct the issued latent exactly, and accept only inputs within distance $r$ of it.

\subsection{Primitives and Parameters}
The proposed construction uses the following primitives and parameters:
\begin{enumerate}
\item A pseudorandom error-correcting code with message space $\mathcal M=\bits^{\ell}$, codeword space $\mathcal C=\bits^d$ and decoding radius $\tau d$ for some $\tau\in(0,\tfrac12)$, with $d=\mathrm{poly}(\lambda)$ and $d\ge\lambda$, so that $e^{-\Omega(d)}$ is negligible in $\lambda$.
\item A pseudorandom function $\PRF:\mathcal K_2\times\bits^{\ell_s}\to\bits^{*}$ that supplies the encoder's coins, as in the $\mathsf{PRC}^{\mathrm{sharp}}$ transformation of~\cite{AACDG25}. Deriving the coins with a keyed PRF, rather than from the seed directly, is what lets the standard PRC assumptions apply.
\item A seed length $\ell_s<\ell$ with $\ell_s=\omega(\log\lambda)$ (concretely, $\ell_s=100$); a payload is $\sigma\|m$ with seed $\sigma\in\bits^{\ell_s}$ and message $m\in\bits^{\ell-\ell_s}$, where $m$ is fixed by the provider and public.
\item A half-normal generator $\HN:\bits^{\ell_s}\rightarrow\R_{\ge0}^d$ that is pseudorandom: on a uniformly random seed, its output is computationally indistinguishable from $d$ i.i.d.\ half-normal samples.
\item A sampler $\Orth(d;k_3)$ that, on uniformly random coins $k_3\in\bits^{\ell_A}$, outputs a uniformly random (Haar-distributed) $d\times d$ orthonormal matrix; we write $\Orth(d)$ when the coins are fresh.
\item The angular distance $\dist(x,y)=\angle(x,y)=\arccos\big(\langle x,y\rangle/(\norm x\norm y)\big)$; it is a pseudometric on $\R^d\setminus\{0\}$ and a metric on directions, i.e.\ on the unit sphere~\cite{vandongen2012}. We also fix the suppression threshold $r<\min(\pi\tau,\rmax)$, an angle.
\end{enumerate}
The key $k=(k_1,k_2,k_3)$ consists of the PRC key, the PRF key, and the coins of the secret transform $A=\Orth(d;k_3)$.

\textbf{Why measure distortion as an angle.} The detector is scale-invariant: it reads the signs of the latent and compares
directions, and inversion returns latents at an arbitrary scale. Rescaling a
latent therefore changes nothing for the detector, yet costs $\ell_2$
distortion, so the angle is the quantity that detection depends on.
An $\ell_2$ budget would also make the comparison with white noise unfair. With
a perturbation of norm $\varepsilon<\norm{s_w}$, an adversary who aims it to
tilt the latent as far as possible reaches the angle
$\arcsin(\varepsilon/\norm{s_w})$, whereas white noise of the same norm is
nearly orthogonal to $s_w$ in high dimension and reaches only about
$\arctan(\varepsilon/\norm{s_w})$. Every adversary would thus appear to beat
white noise without learning anything about the key. This gap comes from the
geometry of the perturbation, not from any weakness of the watermark, and an
angular budget removes it.

\subsection{Algorithm}

\begin{algorithm}
\caption{$\KeyGen(\lambda)$}\label{alg:keygen}
\begin{algorithmic}[1]
\STATE $k_1\gets\mathsf{PRC.KeyGen}(\lambda)$, $k_2\getsr\mathcal K_2$, $k_3\getsr\bits^{\ell_A}$
\RETURN $k=(k_1,k_2,k_3)$
\end{algorithmic}
\end{algorithm}

\begin{algorithm}
\caption{$\Smp_k(\sigma)$, with $k=(k_1,k_2,k_3)$, $A=\Orth(d;k_3)$ and fixed message $m$}\label{alg:sample}
\begin{algorithmic}[1]
\STATE $c\gets\Enc(k_1,\sigma\|m;\PRF_{k_2}(\sigma))$ \hfill\COMMENT{coins derived from $\sigma$}
\STATE $x\gets\Lat(\sigma,c)$
\RETURN $y\gets xA$
\end{algorithmic}
\end{algorithm}

\begin{algorithm}
\caption{$\Rec_k(x)$: decode and reconstruct in unrotated coordinates, with $k=(k_1,k_2,k_3)$}\label{alg:rec}
\begin{algorithmic}[1]
\STATE $\mathit{res}\gets\Dec(k_1,\sgn(x))$
\IF{$\mathit{res}=\bot$}
  \RETURN $\bot$
\ENDIF
\STATE parse $\mathit{res}$ as $(\sigma'\|m',c')$
\RETURN $\Lat(\sigma',c')$ \hfill\COMMENT{the unrotated issued latent $x$ decodes to}
\end{algorithmic}
\end{algorithm}

\begin{algorithm}
\caption{$\Det_k(y)$, with $k=(k_1,k_2,k_3)$ and $A=\Orth(d;k_3)$}\label{alg:detect_simple}
\begin{algorithmic}[1]
\STATE $x\gets yA^{\top}$ \hfill\COMMENT{undo the secret transform}
\STATE $\hat x\gets\Rec_k(x)$
\IF{$\hat x\ne\bot$ \textbf{and} $\dist(x,\hat x)\le r$}
  \RETURN $1$
\ENDIF
\RETURN $\bot$
\end{algorithmic}
\end{algorithm}

\begingroup
\addtocounter{algorithm}{-1}
\renewcommand{\thealgorithm}{\arabic{algorithm}$^{*}$}
\def\theHalgorithm{\arabic{algorithm}star}
\begin{algorithm}
\caption{$\Det^{*}_k(y)$: detection with a second decode, with $k=(k_1,k_2,k_3)$ and $A=\Orth(d;k_3)$}\label{alg:detect}
\begin{algorithmic}[1]
\IF{$\Det_k(y)=1$}
  \RETURN $1$
\ENDIF
\STATE $x\gets yA^{\top}$, $\hat x\gets\Rec_k(x)$ \hfill\COMMENT{as in Algorithm~\ref{alg:detect_simple}}
\IF{$\hat x=\bot$}
  \RETURN $\bot$
\ENDIF
\STATE $x_\perp\gets x-\dfrac{\langle x,\hat x\rangle}{\|\hat x\|_2^2}\,\hat x$ \hfill\COMMENT{remove the first candidate}
\STATE $\hat x'\gets\Rec_k(x_\perp)$
\IF{$\hat x'\ne\bot$ \textbf{and} $\dist(x,\hat x')\le r$}
  \RETURN $1$ \hfill\COMMENT{or the decoded message}
\ENDIF
\RETURN $\bot$
\end{algorithmic}
\end{algorithm}
\endgroup

As in PRC~\cite{prc} and Gaussian Shading~\cite{gs}, the watermark codeword is encoded in the signs of the starting point. A seed $\sigma\in\bits^{\ell_s}$ and a codeword $c\in\bits^d$ determine the latent
\[
\Lat(\sigma,c)=(2c-\mathbf 1)\circ\HN(\sigma)\in\R^d,
\]
whose signs are $c$ and whose magnitudes $\HN(\sigma)$ are a deterministic expansion of $\sigma$. The sampler (Algorithm~\ref{alg:sample}) derives the encoder's coins from the same seed, $\varrho=\PRF_{k_2}(\sigma)$, so the issued latent is a deterministic function of $(k,\sigma)$.

The difference lies in detection (Algorithm~\ref{alg:detect_simple}). Existing detectors read the sign pattern, run the PRC decoder, and accept whenever decoding succeeds. Ours continues from there: decoding returns the seed $\sigma'$ and the codeword $c'$, from which Algorithm~\ref{alg:rec} reconstructs the issued latent exactly, and the detector accepts only if the input lies within angle $r$ of it. Every failure returns the same symbol $\bot$.

\subsection{The Second Decode}\label{subsec:second_decode}

Algorithms \ref{alg:detect} and \ref{alg:detect_simple} are identical, up to the second decode. The second decode ensures that the detector finds the issued latent whenever the input is within $r$ of one, also for thresholds above $\pi/4$, where a single decode can return the wrong latent.

Issued latents are nearly orthogonal (i.e. at an angle close to $\pi/2$ from one another), so for any input $x$ the squared cosines $\cos^2\angle(x,x_j)$ over the issued latents $x_j$ sum to at most one, up to a small error (Bessel's inequality). An input within $r$ of an issued latent has squared cosine at least $\cos^2 r$ with it. For $r<\pi/4$ this exceeds one half, so only one issued latent can be that close, and Algorithm~\ref{alg:detect_simple} finds it. For $r>\pi/4$, two issued latents can be almost equally close to the input. The decoder reads only signs, whose Hamming distances track angles only approximately, so it may return the farther of the two, and the angle check then rejects an input that should be accepted. Algorithm~\ref{alg:detect} handles this case: it projects the rejected candidate out of the input and decodes again (lines~8 and~9). The projection removes the candidate's component and leaves the other latent's component unchanged, so the remainder is orthogonal to the rejected candidate and closer to the other latent than the input was, and the second decode returns it. Two decodes suffice for $r<\rmax$: there $\cos^2 r>1/3$, so at most two issued latents can be that close.

This procedure is not a heuristic. Lemmas~\ref{lem:first} and~\ref{lem:second} (Appendix~\ref{appendix:proofs}) show that, for every $r<\min(\pi\tau,\rmax)$ and every input chosen without the key that lies within $r$ of an issued latent, Algorithm~\ref{alg:detect} recovers that latent and accepts, except with negligible probability. Proposition~\ref{prop:robust} rests on this guarantee. Henceforth, Algorithm \ref{alg:detect} will be used by default during detection. 

The second decode does not depend on the rest of our construction. It applies to any detector that can recover the codeword behind a decoded candidate and check it against the input: decode, verify, remove the rejected candidate, and decode again. It might be of independent interest for other latent-based
schemes, and we study it only for our construction.

\subsection{Security of the Construction}

Propositions~\ref{prop:pseudorandom}--\ref{prop:robust} show that the construction satisfies Conditions 1--3 of Section~\ref{sec:analysis}; security then follows from Theorem~\ref{theorem:main}. The proofs are in Appendix~\ref{appendix:proofs}.

\begin{proposition}[Condition~\ref{cond:pseudorandom} holds]\label{prop:pseudorandom}
If the instantiated $\mathsf{PRC}$ is computationally indistinguishable from an ideal PRC (Section~\ref{subsection:prc_code}), $\PRF$ is a pseudorandom function, $\HN$ is pseudorandom, and $\ell_s=\omega(\log\lambda)$, then Condition~\ref{cond:pseudorandom} holds.
\end{proposition}
The signs of an issued latent are a PRC codeword and its magnitudes are pseudorandom, so the latent looks Gaussian.

\begin{proposition}[Condition~\ref{cond:feedback_suppression} holds]\label{prop:feedback_suppression}
Under the assumptions of Proposition~\ref{prop:pseudorandom}, the construction satisfies Condition~\ref{cond:feedback_suppression} with either detector; in fact it holds for every query of a PPT adversary, even one that is given $A$ (but not $k_1,k_2$).
\end{proposition}
Both detectors accept only inputs within $r$ of a latent they have reconstructed, and with an ideal PRC a reconstructed latent is an issued one.

\begin{proposition}[Condition~\ref{cond:robust} holds]\label{prop:robust}
Under the assumptions of Proposition~\ref{prop:pseudorandom}, the construction with the detector $\Det^{*}$ (Algorithm~\ref{alg:detect}) satisfies Condition~\ref{cond:robust} for every suppression threshold $r<\min(\pi\tau,\rmax)$, where $\tau d$ is the decoding radius of the PRC. With the detector $\Det$ (Algorithm~\ref{alg:detect_simple}), it satisfies Condition~\ref{cond:robust} for every $r<\min(\pi\tau,\pi/4)$.
\end{proposition}
The secret transform hides the sign pattern from a sampler-only adversary: its perturbation flips signs as random noise would, and at an angle below $\pi\tau$ the decoder still recovers the seed. Inputs close to two issued latents are handled by the second decode, as explained in Section \ref{subsec:second_decode}

\begin{theorem}[Security of the construction]\label{thm:construction}
Under the assumptions of Proposition~\ref{prop:pseudorandom}, the construction with the detector $\Det^{*}$ is computationally robust up to radius $r$ against adversaries with access to both $\Os$ and $\Od$, for every suppression threshold $r<\min(\pi\tau,\rmax)$. With the detector $\Det$, the same holds for every $r<\min(\pi\tau,\pi/4)$.
\end{theorem}
\begin{proof}
By Propositions~\ref{prop:pseudorandom}--\ref{prop:robust}, the construction satisfies Conditions~\ref{cond:pseudorandom}--\ref{cond:robust}, so the claim follows from Theorem~\ref{theorem:main}.
\end{proof}

\begin{proposition}[Secrecy of the transform]\label{prop:secrecy}
Under the assumptions of Proposition~\ref{prop:pseudorandom}, let $\Adv^{\Os,\Od}$ be a
PPT adversary and $V$ its view (its coins and the transcript of its queries and
answers). Then
$
(V,A)\stackrel{c}{\approx}(V,A'),
$
where $A$ is the secret transform and $A'\getsr\Orth(d)$ is sampled independently
of $V$.
\end{proposition}
\begin{proof}
The reductions in the proof of Proposition~\ref{prop:pseudorandom} sample $A$ themselves, so Condition~\ref{cond:pseudorandom}, and hence Lemma~\ref{lemma:main}, hold for our construction even when $A$ is revealed to the adversary at the end of the game (after all its queries, so Lemma~\ref{lem:h2h1} applies unchanged). Thus $(V,A)$ in $\Hw2$ is computationally indistinguishable from $(V,A)$ in $\Hw0$, where neither oracle depends on $A$, so that $(V,A)\equiv(V,A')$ for an independent $A'\getsr\Orth(d)$.
\end{proof}
In particular, the attack of~\cite{detattack}, which reconstructs $A$ from detector queries, does not apply to our construction.

\textbf{Undetectability and false positives.}\label{sec:undetectability} Condition~\ref{cond:pseudorandom} is computational undetectability: watermarked latents are indistinguishable from samples of $\Normal(0,I_d)$. The false-positive rate is negligible. An unwatermarked latent is independent of the key, so by Condition~\ref{cond:feedback_suppression} it is accepted only if it lies within $r$ of an issued latent, which for a Gaussian sample happens with probability $e^{-\Omega(d)}$.

\section{Evaluation}
\label{sec:eval}


Our guarantee is computational robustness in latent space, against an adversary with detector access, up to the angle $r$ (Theorem~\ref{theorem:main}). The evaluation answers four questions. (1)~Can the construction be instantiated with a usable suppression threshold $r$ (Section~\ref{section:expt_radius})? (2)~What does feedback suppression cost in missed detections (Section~\ref{sec:eval:cost})? (3)~Does the guarantee hold against black-box attacks with detector access (Section~\ref{sec:eval:latent})? (4)~How does the scheme behave against removal attacks in pixel space, which lie outside our threat model (Section~\ref{sec:eval:pixel_attacks})?

\subsection{Setup}
\label{section:expt_setup}

\textbf{LDM and dataset.}
We use Stable Diffusion~2.1~\cite{rombach2021highresolution} with default settings, and prompts from the Stable Diffusion Prompts dataset\footnote{\url{https://huggingface.co/datasets/Gustavosta/Stable-Diffusion-Prompts}}. Latent-space results (Sections~\ref{section:expt_radius} and~\ref{sec:eval:latent}) are averaged over 200 watermarked starting points. Due to computational constraints, pixel-space results, which require running the LDM, are averaged over 100 images generated from randomly sampled prompts.

\textbf{System.}
Intel Xeon E5-2620~v4, 256\,GB RAM, Ubuntu 20.04, NVIDIA Tesla V100.

\textbf{Watermark.}
We build on the open-source code of the PRC watermark~\cite{prc} and the boundary-hiding defense~\cite{ccs}, with their default parameters. In our construction, the PRC payload carries a seed of $\ell_s=100$ bits, from which the magnitudes of the starting point and the encoder's coins are derived (Section~\ref{sec:construction}); the remaining payload bits carry the message. The detector uses $d=4\times64\times64$ and the suppression threshold $r$ chosen in Section~\ref{section:expt_radius}; since $\dist$ ignores scale, inverted latents need no normalisation. The baseline, written PRC-BH, is the boundary-hiding scheme~\cite{ccs}, whose detector accepts any input that decodes. The watermarking schemes are initialized using their respective key generation algorithms (e.g. Algorithm~\ref{alg:keygen} in ours).

\textbf{White noise.}
Following~\cite{ccs}, random noise is our reference perturbation: any watermark is removed by enough noise, so the question is whether an attacker can remove it with less. In latent space, white noise at angle $T$ rotates the latent by exactly $T$ in a uniformly random direction. We report all latent distortions as angles; an angle $\theta$ corresponds to additive noise of $\ell_2$ norm $\tan\theta$ times the norm of the latent.

\textbf{Attacks.}
\emph{Latent space} (our threat model): the adversary has watermarked samples and oracle access to the detector's verdict. We run two decision-based attacks, HopSkipJump~\cite{chen2020hsja} and Sign-OPT~\cite{cheng2020signopt}, on the watermark detector.
\emph{Pixel space} (outside the threat model): (a)~the regeneration attacks of~\cite{regen}, both the VAE-compression and diffusion variants; and (b)~WEvade-B-Q~\cite{jiang2023wevade}, a query-based black-box attack on the watermark detector.

\textbf{Metric.}
The \emph{detection rate} is the fraction of watermarked inputs that a detector accepts; higher is better.

\subsection{Choosing the Suppression Threshold $r$}
\label{section:expt_radius}



The suppression threshold $r$ is a fixed parameter of the detector. We want it as large as possible, since inputs beyond $r$ are declined, but it must be small enough that the decoder still recovers the seed from inputs within $r$ (Condition~\ref{cond:robust}). Proposition~\ref{prop:robust} requires $r<\min(\pi\tau,\rmax)$, where $\rmax\approx54.7^\circ$ and $\pi\tau$ depends on the decoding radius of the PRC, which we estimate empirically.

\textbf{Procedure.} Sample watermarked latents with
Algorithm~\ref{alg:sample}, add isotropic Gaussian noise of norm
$\sigma\sqrt d$, and record whether $\mathsf{Dec}$ recovers the seed.
Sweeping $\sigma$ gives the decoding rate as a function of the angle
$\arctan\sigma$. At the chosen $\sigma^\ast$
we run $N = 3\times10^5$ trials and bound the failure rate by the
one-sided $95\%$ Clopper--Pearson interval.

\textbf{\boldmath Choice of $r$.} We set $r = \arctan(1.3) = 52.4^\circ$,
i.e.\ $\sigma^\ast = 1.3$. At this angle the decoder recovered the seed in all $3\times10^5$ trials. With this choice of $r$, random noise at angle $r$ therefore removes the watermark with probability at most $1.0\times10^{-5}$.

For context, $r=52.4^\circ$ corresponds to cosine
similarity $0.61$ and to additive white noise of $\ell_2$ norm $1.3\sqrt d$ on an existing latent of $\ell_2$ norm of approximately $\sqrt{d}$. A pair of unrelated independently sampled latents are
$\approx90^\circ$ away from each other.

\textbf{Overhead.}\label{sec:eval:overhead}
Our construction adds negligible overhead to the boundary-hiding
scheme~\cite{ccs}. Its main cost, $1.07$\,GB of GPU memory for the dense
secret transform at $d=16{,}384$, is inherited from~\cite{ccs}. At detection
time, reconstructing the issued latent from the decoded seed and checking
the angle add a time that averages out to essentially zero in our
measurements, negligible next to the inversion and decoding that both
detectors require.

\subsection{The Cost of Suppression}
\label{sec:eval:cost}

Our detector declines every input farther than $r$ from the issued latent, even if it still decodes, whereas the baseline accepts any input that decodes. Our detector is thus stricter. It never accepts an input that the baseline declines, so suppression cannot raise the false-positive rate. But it misses watermarked content whose latent has moved by more than $r$ and still decodes. This section measures how often that happens.

\textbf{Latent space.}
The baseline withstands white noise up to $63.8^\circ$ on average (Table~\ref{tab:latent_bb}), whereas our detector declines beyond $r=52.4^\circ$ by design. This is the tolerance to random noise that we give up.

\textbf{Pixel space: benign transformations.}\label{section:expt_pixel_benign}
We apply $44$ common transformations to $100$ watermarked images: JPEG
($q\in\{95,\dots,30\}$) and WebP ($q\in\{90,70,50\}$) compression, Gaussian
noise ($\sigma\in\{2,\dots,20\}/255$), Gaussian blur, median filtering,
down/up-scaling, and brightness, contrast, saturation, gamma and sharpness
edits. Each transformed image is inverted and passed to both detectors. Full results, with PSNR, SSIM and the angle of the inverted latent, are in
Table~\ref{tab:benign_full}, Appendix~\ref{appendix:evals}.

Over all transformations, the detection rate is $0.970$ for our detector and $0.986$ for the baseline. Our detector detects every image under $27$ of the $44$ transformations,
including all tone and colour edits, sharpening and resizing, and its detection rate stays at
$\ge0.99$ whenever PSNR $\ge35$\,dB. It falls below $0.90$ only under
JPEG $q=30$, WebP $q=50$ and noise $\sigma\ge13$, all of which visibly
degrade the image. The detection rate follows the
angle of the inverted latent, not PSNR: tone edits reach PSNR $16.9$\,dB yet move the
latent by at most $19^\circ$ and are always detected.

The gap between the two detectors comes from $71$ images ($1.6\%$) that
still decode but whose inverted latents lie beyond the threshold, at $52^\circ$--$59^\circ$. This is the cost of suppression on benign content. A further $62$ images are missed by both detectors: they no longer decode, with
inverted latents at $56^\circ$--$72^\circ$. That loss comes from the inversion step shared by all latent
watermarks. Section~\ref{sec:eval:latent} shows what this cost buys.

\subsection{Black-Box Attacks with Detector Access}
\label{sec:eval:latent}

This experiment is inside our threat model. It asks whether an attacker who queries the detector can remove the watermark with less distortion than random noise.

\textbf{Setup.}
We run two decision-based black-box
attacks from the adversarial-examples literature, HopSkipJump
(HSJA)~\cite{chen2020hsja} and Sign-OPT~\cite{cheng2020signopt}, on $200$ watermarked latents. Each
searches for the smallest perturbation that makes the detector
decline, using only the detector's verdicts. For each latent we measure two angles: the smallest angle at which white noise removes the watermark, and the smallest angle reached by the better of the two attacks. An attack that learns something from the detector reaches a smaller angle than white noise.

\textbf{Baselines.}
The original PRC watermark~\cite{prc} and boundary hiding (BH)~\cite{ccs}
behave identically under white noise: BH only applies a secret orthogonal
transform, which preserves angles. Against black-box attacks BH is the
stronger of the two, since without the transform the attacker can flip the
smallest coordinates directly~\cite{ccs}. Given the cost of the attacks, we
therefore attack BH only, and report its white-noise angle for both.

\textbf{Results.}
Table~\ref{tab:latent_bb} summarises the results. Against PRC-BH, the attack
removes the watermark on every latent at $33.1^\circ$ on average, about half the $63.8^\circ$ that
white noise needs ($0.32\times$ in $\ell_2$ norm): detector
access leaks the decision boundary that the secret transform hides from a
sample-only adversary. Against our detector, both attacks end at the threshold $r=52.4^\circ$ in every run, which is the angle white noise needs. No run ended below
$0.98\,r$ ($0/200$, so the probability of beating white
noise is below $1.5\%$ at $95\%$ confidence). The attacks gain nothing from querying our detector, which is consistent with
Theorem~\ref{theorem:main}.

Our white-noise angle is lower than the baseline's ($52.4^\circ$ against $63.8^\circ$) because our detector declines beyond $r$ by design (Section~\ref{sec:eval:cost}). The comparison that matters for an attacker is $52.4^\circ$ against $33.1^\circ$: removing our
watermark requires $1.65\times$ the angle ($2.08\times$ the $\ell_2$ norm)
needed to remove PRC-BH by the strongest adversary we ran. For context, in our image experiments a distortion of $33^\circ$ corresponds
to the latent change caused by moderate JPEG compression (quality around
$60$), whereas $52^\circ$ exceeds that caused by severe JPEG compression at
quality $30$ ($45^\circ$) or Gaussian noise at $\sigma=20/255$ ($48^\circ$).

\begin{table}
  \centering
  \caption{Black-box attacks with detector access, $200$ latents, $d=16{,}384$,
           $r=52.4^\circ$ ($\sigma^\ast=1.3$). Angles are in degrees (mean,
           95\% CI). The $\ell_2$ rows give the equivalent white-noise level $\tan\theta$, i.e.\ the
$\ell_2$ norm of the perturbation in multiples of $\sqrt d$.  Ratios are means of
           per-latent ratios.}
  \label{tab:latent_bb}
  \resizebox{\columnwidth}{!}{%
  \begin{tabular}{lcc}
    \toprule
                                        & PRC-BH & Ours \\
    \midrule
    Angle white noise needs             & $63.8$ {\scriptsize[63.7, 63.8]} & $52.4$ \\
    \quad equivalent $\ell_2$           & $2.03$ & $1.30$ \\
    \midrule
    Angle the best attack needs         & $33.1$ {\scriptsize[32.6, 33.4]} & $52.4$ \\
    \quad equivalent $\ell_2$           & $0.65$ & $1.30$ \\
    \midrule
    Attack\,/\,white noise (angle)      & $0.52$ {\scriptsize[0.51, 0.52]} & $1.00$ \\
    Runs beating white noise            & $200/200$ & $0/200$ \\
    \midrule
    \multicolumn{3}{l}{Distortion to remove, ours\,/\,PRC-BH: $1.65$ {\scriptsize[1.57, 1.79]} (angle), $2.08$ ($\ell_2$)} \\
    \bottomrule
  \end{tabular}%
  }
\end{table}

\subsection{Removal Attacks in Pixel Space}
\label{sec:eval:pixel_attacks}

Our theorem concerns distortion of the latent. An attacker who edits the image moves the latent only indirectly, through the VAE and the inversion, and a moderate change to the image can move the inverted latent far. These attacks are therefore outside our threat model. We evaluate them to see how the scheme behaves in practice.

\subsubsection{Regeneration Attack}
\label{sec:eval:regen}

We evaluate the regeneration attacks of Zhao et al.~\cite{regen}: a
\emph{VAE} round trip through the attacker's Stable Diffusion autoencoder,
and \emph{diffusion} regeneration, which noises the image latent to timestep
$t$ (out of $1000$) and denoises it with a clean model. We use the
default $t=60$ from their code implementation, and additionally $t\in\{20,50,100\}$, on $100$ images.

\textbf{Results.}
Table~\ref{tab:regen} shows the results. Both detectors detect every image after the VAE round trip and after diffusion
up to $t=50$. At the default $t=60$ our detection rate is $0.98$, against $1.00$ for the baseline, and at $t=100$ it is $0.84$, against $0.99$. Every image that only our detector misses still decodes, but its inverted latent lies
beyond the threshold $r$. This is the cost of suppression (Section~\ref{sec:eval:cost}) under a strong attack.

\begin{table}
\centering
\caption{Regeneration attacks~\cite{regen} on $100$ images. Attacks get stronger from top to bottom: image quality against the original (PSNR, SSIM) falls, and the median angle between the inverted latent and the issued latent grows towards $r=52.4^\circ$. The detection rate is the fraction of attacked images still detected (higher is better). The two detectors differ only in the last two rows (bold).}
\label{tab:regen}
\footnotesize
\setlength{\tabcolsep}{4pt}
\begin{tabular}{@{}lccccc@{}}
\toprule
 & \multicolumn{3}{c}{Attack strength} & \multicolumn{2}{c}{Detection rate $\uparrow$} \\
\cmidrule(lr){2-4}\cmidrule(lr){5-6}
Attack & PSNR (dB) & SSIM & Angle ($^\circ$) & PRC-BH & Ours \\
\midrule
VAE round trip      & 33.7 & 0.94 & 19 & 1.00 & 1.00 \\
Diffusion, $t=20$   & 32.0 & 0.91 & 24 & 1.00 & 1.00 \\
Diffusion, $t=50$   & 28.1 & 0.86 & 36 & 1.00 & 1.00 \\
Diffusion, $t=60$   & 26.6 & 0.77 & 42 & 1.00 & \textbf{0.98} \\
Diffusion, $t=100$  & 25.0 & 0.71 & 48 & 0.99 & \textbf{0.84} \\
\bottomrule
\end{tabular}
\end{table}

\subsubsection{Adversarial Attack on the Detector}
\label{sec:eval:pixel_bb}

We run WEvade-B-Q~\cite{jiang2023wevade}, a query-based black-box attack
that starts from the mildest JPEG compression that evades detection and
refines it with HopSkipJump~\cite{chen2020hsja} using only the
detector's verdict. It is the pixel-space counterpart of the attacks of Section~\ref{sec:eval:latent}. Every query requires a full inversion, so one attack
takes up to about 8 hours per image whichever detector is attacked, and we evaluate 10 images. The
question is whether the attack can find an evading image whose inverted
latent lies \emph{within} the threshold $r$, which
Theorem~\ref{thm:construction} says no efficient adversary should find.

\textbf{Results.} The attack finds no such image. It produces an evading image for each of the 10 images, and in every case the inverted latent lies just beyond the threshold, at most $2\%$ above $r$. To evade our detector, the attack therefore had to move the latent as far as random noise would; querying the detector gave it no shortcut, exactly as in latent space
(Section~\ref{sec:eval:latent}). This is the outcome the theorem predicts.

The evading images have mean PSNR 29.4\,dB (range 23.8--36.8). We did not run this attack against the baseline. In latent space, the corresponding attack removes the baseline watermark at $33.1^\circ$, far inside the $52.4^\circ$ needed against ours. What the attack exploits here is the image-to-latent step, not the detector: a moderate change to the image is enough to move the inverted latent by more than $r$ (Section~\ref{subsection:discussion_comprobust_guarantee}).
\section{Discussion}


\subsection{What Remains Outside the Guarantee?} \label{subsection:discussion_comprobust_guarantee}

Our guarantee covers distortion of the latent: up to radius $r$, no PPT adversary with detector access removes the watermark. It does not cover perturbations in image space. In this it follows prior work on latent-based watermarks, whose guarantees and attacks are likewise stated in latent space (see Section~\ref{subsubsec:undetectability} for examples of such work). With the latent-space component secured, an attacker is left with the rest of the pipeline, such as the inversion algorithm or VAE. This is what we observe. Every image-level removal inverts to a latent beyond the threshold $r$; what these attacks exploit is that the VAE and inversion can map a moderately altered image far from its issued latent.
The requirement on the pipeline is that images that should count as the same, such as an image and its JPEG-compressed version, should admit similar latent-space representations after inversion. Progress on this stability, a problem independent of watermark design, transfers directly to our scheme with the guarantee unchanged. So does a stronger code, which permits a larger $r$, up to $\rmax$, and hence fewer missed detections (Section~\ref{sec:eval:cost}).



\subsection{On the Assumptions} \label{subsection:discussion_assumptions}

Theorem~\ref{theorem:main} depends only on Conditions~1--3. Our construction meets them under three assumptions on its
primitives: the PRC is indistinguishable from an ideal PRC, $\HN$ is pseudorandom, and
$\PRF$ is a pseudorandom function. Our experiments use the PRC implementation of~\cite{prc}; they are supporting evidence for the ideal-PRC assumption, not a proof of it. A code for which the assumption is better
supported, e.g.\ the ideal PRC constructions of~\cite{AACDG25}, can be swapped in
without changing the proof. The guarantee is also asymptotic; Section~\ref{section:expt_radius} reports the failure rate we measure at $d=16{,}384$.

 Finally, our proof assumes that the detector reveals nothing beyond its verdict. If its two failure cases, decoding failure and the distance check, can be told apart, e.g.\ through timing, an adversary learns the verdict of the decode-only detector of~\cite{ccs,prc}, as in padding-oracle attacks~\cite{vaudenay2002paddingoracle}; an implementation should therefore run every step regardless of the input.

\section{Related Work}

\subsection{Watermarking AI-Generated Content}
Watermarks for LDM outputs fall into three groups~\cite{zhao2025sok}.
Post-processing methods embed a signal in the generated image, either
with classical pixel- or frequency-domain techniques or with learned
encoder--decoder networks~\cite{jia2021mbrs,cao2024survey}. In-process
methods alter the model, e.g.\ by fine-tuning the decoder~\cite{fernandez2023stablesig}
or injecting a signal during denoising~\cite{gesny2026guidance}, and
rely on a separately trained detector that can be removed by further
fine-tuning~\cite{hu2024unstable}. Pre-processing (latent-based) methods
sample the starting point from a keyed distribution and detect by
inversion~\cite{treering, gs, gspp, prc}.
Tree-Ring is detectable from samples~\cite{yang2024averaging}; Gaussian
Shading is undetectable only with fresh nonces; the PRC watermark is the
first provably undetectable scheme~\cite{prc}.
Seed-based provenance schemes such as NoisePrints~\cite{noiseprints}
and proof-of-authorship~\cite{poa} also anchor verification in
the starting point, but target attribution rather than removal
resistance. Our construction is latent-based and inherits
undetectability from the PRC.

\subsection{Removal Attacks and Defenses}
Regeneration attacks regenerate the image through a diffusion model
or VAE and strip post-processing watermarks~\cite{regen};
WEvade mounts query-based black-box attacks on the detector in pixel
space~\cite{jiang2023wevade}. For latent-based schemes,
\cite{ccs} showed that undetectability does not imply
unremovability: the PRC detector exposes its Hamming boundary, and
flipping the smallest coordinates removes the watermark at a fraction of
the white noise cost. Their defense hides the boundary behind a secret
orthogonal transform and is provably secure against a sample-only
adversary. \cite{detattack} showed that, given batched detector access, the transform can be recovered with $\tilde{O}(d^2)$ queries that can be issued in parallel, making recovery efficient. They then proposed per-sample transforms to hide the long-term key, but also showed that an adaptive adversary with detector access can still succeed, at the cost of significantly more queries  and cannot be parallelized.
We close this gap: querying the watermark sampler and detector reveals negligible information. 

\subsection{Detector-Query Attacks on Traditional Watermarking Schemes}
Adaptive detector-query attacks have long been studied in traditional, host-based watermarking, including sensitivity attacks and formal analyses of the query complexity of removal~\cite{LinnartzVanDijk1998,LiChang2003}. Proposed defenses include randomized detection, monitoring query histories, and modifying detection boundaries~\cite{ElChoubassiMoulin2009,BarniEtAl2014,QuiringEtAl2018}. However, randomized detectors can retain exploitable vulnerabilities~\cite{ElChoubassiMoulin2009}, and modern query-based attacks remain effective against learned watermarking systems even after adversarial training~\cite{jiang2023wevade}. These results highlight the difficulty of defending against removal attacks with adaptive queries, particularly when seeking guarantees against all PPT adversaries. Our feedback suppression follows the early idea of limiting what the detector reveals~\cite{LinnartzVanDijk1998}; the difference is that we prove that the remaining responses give a PPT adversary no advantage.

\subsection{Notions of Robustness}
Certified robustness for classifiers, e.g.\ via randomized smoothing~\cite{cohen2019certified}, has been applied to image watermarks~\cite{certwm}: the watermark is guaranteed to survive every perturbation within a radius, but the radius is small since it must stop at the nearest removing perturbation. For PRC watermarks this radius is especially small, as flipping the $\tau d$ smallest-magnitude coordinates suffices~\cite{ccs}. Noise robustness also has an unconditional limit for PRC-style watermarks: no scheme survives once more than half of the codeword bits are corrupted, and a crop-and-resize suffices to reach that point for the PRC watermark~\cite{codinglimits}. For classifiers, computational robustness requires that adversarial perturbations, though they exist, cannot be found by any efficient adversary~\cite{gjmm20}. Our notion transfers this idea to watermarks: within the radius $r$, removing perturbations exist, but they are hidden by the key from every PPT adversary. 

\section{Conclusion}
We introduced computational robustness for latent-based watermarks:
a radius $r$ within which no PPT adversary, regardless
of its strategy (e.g., adaptive or optimization-based), has a
non-negligible advantage over a naive white noise adversary in removing
the watermark. We gave three sufficient conditions for this guarantee
and a construction that satisfies them. To the best of our knowledge,
this is the first scheme with a provable removal guarantee under
adaptive detector access.
The guarantee secures the latent space; every image-level removal we observe inverts
outside this radius, so improving the stability of the image-to-latent map
(Section~\ref{subsection:discussion_comprobust_guarantee}) would raise image-level robustness without changing it.


\bibliographystyle{IEEEtran}
\bibliography{ref.bib}




\appendices



\section{Evaluation for Benign Image Perturbations}\label{appendix:evals}
\begin{table}
\centering\scriptsize\setlength{\tabcolsep}{3pt}\renewcommand{\arraystretch}{0.95}
\caption{All $44$ benign transformations on $100$ watermarked images. PSNR and SSIM: transformed vs.\ original image. Angle: angle between the inverted latent and the issued latent (median and maximum over images); our detector accepts within the suppression threshold $r=52.4^\circ$. Detection rate: fraction of images detected (higher is better). PRC-BH: the baseline detector. Ours: the scheme introduced in this paper. The overall detection rate is $0.986$ for PRC-BH and $0.970$ for ours.
}
\label{tab:benign_full}
\begin{tabular*}{\linewidth}{@{\extracolsep{\fill}}lcccccc@{}}
\toprule
\multirow{2}{*}{Setting} & PSNR & \multirow{2}{*}{SSIM} & \multicolumn{2}{c}{Angle ($^\circ$)} & \multicolumn{2}{c}{Detection rate $\uparrow$} \\
\cmidrule(lr){4-5}\cmidrule(lr){6-7}
 & (dB) & & median & max & PRC-BH & Ours \\
\midrule
\multicolumn{7}{l}{\textit{JPEG}}\\
$q=95$ & 40.1 & 0.97 & 14.3 & 55.4 & 1.00 & 0.99 \\
$q=90$ & 37.3 & 0.96 & 17.3 & 57.5 & 1.00 & 0.99 \\
$q=80$ & 34.6 & 0.93 & 24.6 & 60.2 & 0.99 & 0.99 \\
$q=70$ & 33.2 & 0.91 & 29.8 & 62.2 & 0.99 & 0.96 \\
$q=50$ & 31.6 & 0.88 & 37.4 & 64.3 & 0.95 & 0.92 \\
$q=30$ & 30.2 & 0.84 & 45.2 & 67.6 & 0.87 & 0.76 \\
\midrule
\multicolumn{7}{l}{\textit{WebP}}\\
$q=90$ & 39.1 & 0.97 & 16.8 & 57.8 & 1.00 & 0.99 \\
$q=70$ & 34.2 & 0.92 & 31.0 & 62.7 & 0.96 & 0.92 \\
$q=50$ & 32.8 & 0.90 & 37.7 & 65.8 & 0.91 & 0.85 \\
\midrule
\multicolumn{7}{l}{\textit{Gaussian noise}}\\
$\sigma=2/255$ & 41.8 & 0.97 & 12.7 & 45.6 & 1.00 & 1.00 \\
$\sigma=4/255$ & 36.0 & 0.91 & 16.6 & 52.9 & 1.00 & 0.99 \\
$\sigma=8/255$ & 30.1 & 0.75 & 26.1 & 59.6 & 0.98 & 0.97 \\
$\sigma=13/255$ & 25.9 & 0.58 & 37.2 & 66.1 & 0.95 & 0.84 \\
$\sigma=20/255$ & 22.3 & 0.42 & 48.2 & 72.1 & 0.79 & 0.63 \\
\midrule
\multicolumn{7}{l}{\textit{Gaussian blur (radius)}}\\
$0.5$\,px & 38.5 & 0.98 & 13.2 & 32.4 & 1.00 & 1.00 \\
$1.0$\,px & 30.5 & 0.87 & 26.4 & 45.0 & 1.00 & 1.00 \\
$1.5$\,px & 28.1 & 0.78 & 37.4 & 55.6 & 1.00 & 0.99 \\
$2.0$\,px & 26.8 & 0.72 & 44.1 & 56.3 & 1.00 & 0.98 \\
\midrule
\multicolumn{7}{l}{\textit{Median filter}}\\
$3\times3$ & 31.8 & 0.88 & 27.4 & 52.5 & 1.00 & 0.99 \\
$5\times5$ & 28.9 & 0.79 & 41.7 & 60.2 & 0.99 & 0.91 \\
\midrule
\multicolumn{7}{l}{\textit{Down/up-scale}}\\
$0.75\times$ & 34.1 & 0.94 & 18.6 & 47.4 & 1.00 & 1.00 \\
$0.5\times$ & 30.7 & 0.87 & 28.5 & 52.3 & 1.00 & 1.00 \\
\midrule
\multicolumn{7}{l}{\textit{Brightness}}\\
$0.7$ & 16.9 & 0.90 & 16.9 & 40.2 & 1.00 & 1.00 \\
$0.8$ & 20.4 & 0.96 & 16.0 & 34.8 & 1.00 & 1.00 \\
$0.9$ & 26.2 & 0.99 & 13.6 & 29.0 & 1.00 & 1.00 \\
$1.1$ & 27.1 & 0.99 & 13.4 & 31.6 & 1.00 & 1.00 \\
$1.2$ & 21.1 & 0.97 & 16.5 & 38.5 & 1.00 & 1.00 \\
$1.3$ & 17.8 & 0.93 & 19.4 & 44.4 & 1.00 & 1.00 \\
\midrule
\multicolumn{7}{l}{\textit{Contrast}}\\
$0.7$ & 24.4 & 0.94 & 16.1 & 41.7 & 1.00 & 1.00 \\
$0.8$ & 27.9 & 0.97 & 14.7 & 36.3 & 1.00 & 1.00 \\
$0.9$ & 33.9 & 0.99 & 13.0 & 28.8 & 1.00 & 1.00 \\
$1.1$ & 34.1 & 0.98 & 13.0 & 32.3 & 1.00 & 1.00 \\
$1.2$ & 28.4 & 0.95 & 15.4 & 36.8 & 1.00 & 1.00 \\
$1.3$ & 25.2 & 0.92 & 18.6 & 44.4 & 1.00 & 1.00 \\
\midrule
\multicolumn{7}{l}{\textit{Saturation}}\\
$0.5$ & 29.3 & 0.98 & 13.4 & 32.2 & 1.00 & 1.00 \\
$0.8$ & 37.1 & 0.99 & 12.0 & 26.6 & 1.00 & 1.00 \\
$1.2$ & 37.0 & 0.99 & 12.0 & 28.2 & 1.00 & 1.00 \\
$1.5$ & 29.5 & 0.97 & 13.0 & 37.7 & 1.00 & 1.00 \\
\midrule
\multicolumn{7}{l}{\textit{Gamma}}\\
$\gamma=0.7$ & 19.2 & 0.94 & 14.2 & 41.7 & 1.00 & 1.00 \\
$\gamma=0.85$ & 25.9 & 0.98 & 12.4 & 33.2 & 1.00 & 1.00 \\
$\gamma=1.2$ & 25.0 & 0.97 & 12.8 & 29.4 & 1.00 & 1.00 \\
$\gamma=1.4$ & 19.8 & 0.90 & 14.6 & 35.2 & 1.00 & 1.00 \\
\midrule
\multicolumn{7}{l}{\textit{Sharpness}}\\
$0.5$ & 39.5 & 0.98 & 13.3 & 38.7 & 1.00 & 1.00 \\
$2.0$ & 33.8 & 0.96 & 14.3 & 43.8 & 1.00 & 1.00 \\
\bottomrule
\end{tabular*}
\end{table}
Table~\ref{tab:benign_full} reports the full results for all $44$ benign
transformations of Section~\ref{section:expt_pixel_benign}, each applied to
$100$ watermarked images. For every setting we give the image quality of the
transformed image (PSNR and SSIM against the original), the angle between its
inverted latent and the issued latent (median and maximum over images), and
the detection rate of the baseline and of our detector at
$r=52.4^\circ$. The detection rate follows the angle closely:
settings whose median angle stays well below $r$ are detected on all or
nearly all images, and all tone and colour edits on every image, while the
losses are concentrated in strong compression and noise. The large
maximum angles at mild settings reflect a small number of images that
invert poorly even when barely altered.

\section{Proofs of Propositions~\ref{prop:pseudorandom}--\ref{prop:robust}}\label{appendix:proofs}

\subsection{Proof of Proposition~\ref{prop:pseudorandom}}
As this is a direct consequence of \cite{ccs}'s undetectability, we present an outline of the proof here for brevity.
\begin{proof}
Consider Algorithm~\ref{alg:sample}. With coins derived from the PRF, the codeword $c$ is pseudorandom, by indistinguishability from an ideal PRC. By a standard hybrid argument, the magnitudes $\HN(\sigma)$ are then pseudorandom as well, so $x=\Lat(\sigma,c)$ is indistinguishable from a sample of $\Normal(0,I_d)$, and so is $xA$~\cite{ccs}. Each reduction in the hybrid samples the components it does not receive from its challenger, including $A$, itself.

\end{proof}
\subsection{Proof of Proposition~\ref{prop:feedback_suppression}}
\begin{proof}
We first replace $\PRF_{k_2}$ by a random function, as in the proof of Proposition~\ref{prop:pseudorandom}, so that the encoder uses fresh coins (the seeds are distinct except with probability $q_s^2/2^{\ell_s}$), and then replace the PRC by an ideal PRC. Both steps change the probability of the event of Condition~\ref{cond:feedback_suppression} only negligibly, because a reduction can check this event efficiently: it has oracle access to the encoder and the decoder, samples $A$ itself, and records the issued latents. For the same reason the argument holds even if the adversary is given $A$.

It remains to bound the event with an ideal PRC. Let $x=x'A^{\top}$. Both detectors output $1$ only if a call to $\Rec_k$ returns a latent $\hat x=\Lat(\sigma',c')$ with $\dist(x,\hat x)\le r$ (line~3 of Algorithm~\ref{alg:detect_simple} or line~10 of Algorithm~\ref{alg:detect}). The ideal decoder returns only payloads that were encoded, so $\sigma'\|m'$ is the payload of an issued latent and $c'$ is its codeword. Hence $\hat xA$ is that issued latent and lies in $\mathcal L$. Since $A$ is orthogonal, $\dist(x',\hat xA)=\dist(x,\hat x)\le r$. So whenever a detector accepts $x'$, it is within $r$ of an issued latent, and the event of Condition~\ref{cond:feedback_suppression} does not occur.
\end{proof}

\subsection{Proof of Proposition~\ref{prop:robust}}

We prove Proposition~\ref{prop:robust} through five lemmas: Lemma~\ref{lem:signconc} is a general concentration statement, and Lemmas~\ref{lem:hidden}--\ref{lem:second} follow the steps of the detector.

\begin{lemma}[Sign concentration under a random rotation]\label{lem:signconc}
Let $p,q\in\R^d\setminus\{0\}$ be fixed with $\angle(p,q)=\alpha$, let $A'\getsr\Orth(d)$, and let $\eta>0$. Then
\[
\big|d_H(\sgn(pA'^{\top}),\sgn(qA'^{\top}))-\tfrac{\alpha}{\pi}d\big|\le\eta d
\]
except with probability $e^{-\Omega(\eta^2 d)}$, where the constant in $\Omega(\cdot)$ is absolute.
\end{lemma}
\begin{proof}
Signs are invariant under positive scaling, and by the invariance of the Haar measure the law of $(pA'^{\top},qA'^{\top})$ depends on $(p,q)$ only through $\norm p,\norm q,\alpha$. We may therefore take $(pA'^{\top},qA'^{\top})=(u_1,\cos\alpha\,u_1+\sin\alpha\,u_2)$ for a uniformly random orthonormal pair $(u_1,u_2)$, which we realise by Gram--Schmidt from independent $g_1,g_2\sim\Normal(0,I_d)$: $u_1=g_1/\norm{g_1}$ and $u_2=(g_2-\rho u_1)/s$ with $\rho=\langle g_2,u_1\rangle$ and $s=\norm{g_2-\rho u_1}$. Then $qA'^{\top}$ is a positive multiple of
\[
(s\cos\alpha-\rho\sin\alpha)\,g_1+\norm{g_1}\sin\alpha\,g_2,
\]
whose signs are those of $\cos\alpha'\,g_1+\sin\alpha'\,g_2$ for the angle $\alpha'$ of the vector $(s\cos\alpha-\rho\sin\alpha,\ \norm{g_1}\sin\alpha)$. This vector differs from $s\,(\cos\alpha,\sin\alpha)$ by a vector of norm at most $|\rho|+\big|\norm{g_1}-s\big|$, so on the event $E_\eta=\{|\rho|\le\eta s,\ |\norm{g_1}-s|\le\eta s\}$ we have $|\alpha'-\alpha|\le c\eta$ for an absolute constant $c$. Since $\rho\sim\Normal(0,1)$, $\norm{g_1}^2\sim\chi^2_d$ and $s^2\sim\chi^2_{d-1}$, $\Pr[E_\eta^c]\le e^{-\Omega(\eta^2d)}$.
For a fixed angle $\beta$, the coordinate pairs of $(g_1,\cos\beta\,g_1+\sin\beta\,g_2)$ are i.i.d.\ bivariate Gaussian with correlation $\cos\beta$, so $N(\beta):=d_H(\sgn g_1,\sgn(\cos\beta\,g_1+\sin\beta\,g_2))\sim\mathrm{Bin}(d,\beta/\pi)$. Moreover, for fixed $(g_1,g_2)$ the map $\beta\mapsto N(\beta)$ is non-decreasing on $[0,\pi]$: writing $t_i=g_{2,i}/g_{1,i}$, coordinate $i$ disagrees iff $\cos\beta+t_i\sin\beta<0$, i.e.\ iff $\beta>\pi/2+\arctan t_i$, and once a coordinate disagrees it stays so. Hence on $E_\eta$, $N((\alpha-c\eta)\vee0)\le N(\alpha')\le N((\alpha+c\eta)\wedge\pi)$, and Hoeffding's inequality for the two binomials gives $|N(\alpha')-\alpha d/\pi|\le(1+c/\pi)\eta d$ except with probability $2e^{-2\eta^2d}$. Rescaling $\eta$ proves the claim.
\end{proof}

\emph{Setting.} Let $\Adv^{\Os}$ denote a PPT adversary with access to $\Os$. Given an issued object $x_1\in\mathcal L$, $\Adv^{\Os}$ outputs $x'=x_1+\delta$ with $\dist(x_1,x')\le r$, using only $\mathcal L$ and its own coins. Since both detectors ignore scale, let $\|x'\|_2=\|x_1\|_2$ and $\theta=\dist(x_1,x')\le r$. As in Proposition~\ref{prop:feedback_suppression}, we first replace $\PRF_{k_2}$ by a random function and argue with an ideal PRC. The issued latents are $x_1,\ldots,x_m\in\mathcal L$ with codewords $c_j=\sgn(x_jA^{\top})$. When the decoder returns $c_j$, $\Rec_k$ reconstructs $x_jA^{\top}$, the unrotated form of $x_j$; since $A$ is orthogonal, the detector's check $\dist(x'A^{\top},x_jA^{\top})\le r$ is the check $\dist(x',x_j)\le r$. For $j\in[m]$ let $y_\perp^{(j)}=x'-\frac{\langle x',x_j\rangle}{\norm{x_j}^2}x_j$ be the projection of $x'$ orthogonal to $x_j$. When the first decode returns $c_j$, the input to the second decode of Algorithm~\ref{alg:detect} is $x_\perp=y_\perp^{(j)}A^{\top}$ (line~8). The index $j$ actually returned depends on the transform, whereas each $y_\perp^{(j)}$ is a fixed function of $(\mathcal L,\delta)$. Finally, fix a constant $\eta>0$, depending only on $r$ and $\tau$, small enough that $r/\pi+(2+C)\eta<\tau$, $\eta<\tfrac12-\tau$, and
\[
\cos r-\kappa(\eta)>2\pi\eta+C\eta,
\]
where $\kappa(\eta):=\sqrt{\max\{0,\,1-2\cos^2(r+2\pi\eta)+C\eta\}}$ and $C$ is a constant depending only on $r$ that collects the $O(\eta)$ terms in the proofs of Lemmas~\ref{lem:first} and~\ref{lem:second}; such $\eta$ exists since $r<\pi\tau$, $\tau<\tfrac12$ and $3\cos^2r>1$. If $r<\pi/4$, we also require $\eta<(\pi/2-2r)/(3\pi)$. The displayed condition is where the bound $r<\rmax$ is used: as $\eta\to0$ it reduces to $\cos r>\sqrt{\max\{0,1-2\cos^2 r\}}$, i.e.\ $3\cos^2 r>1$, i.e.\ $r<\arccos(1/\sqrt3)$. Geometrically, by Bessel's inequality a unit vector has $\sum_i\langle x',\hat x_i\rangle^2\le1$ over any orthonormal $\hat x_1,\hat x_2,\hat x_3$, so it can be within angle $r$ of three mutually orthogonal latents only if $3\cos^2r\le1$; below $\rmax$, at most two issued latents can be candidates, and the second decode is enough.

\begin{lemma}[The transform is hidden]\label{lem:hidden}
Let $A'\getsr\Orth(d)$ be independent of everything else. Then
\begin{equation}\label{eqn:delta_u_comp_ind}
(\mathcal L,\delta,A)\stackrel{c}{\approx}(\mathcal L,\delta,A'),
\end{equation}
so for every efficiently computable $g$,
\begin{equation}\label{eqn:eff_compute}
\big|\Pr[g(\mathcal L,\delta,A)=1]-\Pr[g(\mathcal L,\delta,A')=1]\big|\le\negl(\lambda).
\end{equation}
In particular, with an ideal decoder and for either detector, the probability that the detector outputs $\bot$ on $x'$ changes by at most $\negl(\lambda)$ when $A$ is replaced by $A'$, i.e.\ when the whole configuration $(x_1,\ldots,x_m,x')$ is rotated by an independent Haar matrix.
\end{lemma}
\begin{proof}
The reductions in the hybrid of Proposition~\ref{prop:pseudorandom} sample $A$ themselves and may output it, so that hybrid shows $(\mathcal L,A)\stackrel{c}{\approx}(z_1A,\ldots,z_mA,A)$ with $z_i\sim\Normal(0,I_d)$ and $m=\mathrm{poly}(\lambda)$. Since $z_iA\sim\Normal(0,I_d)$ for every fixed orthogonal $A$, the samples $z_iA$ are independent of $A$ (Condition~1(b) of~\cite{ccs}, established for Haar $A$ by Lemma~1 of~\cite{ccs}). Hence, for $A'\getsr\Orth(d)$ independent of everything else, $(z_1A,\ldots,z_mA,A)\equiv(z_1A,\ldots,z_mA,A')\stackrel{c}{\approx}(\mathcal L,A')$. As $\delta$ is a PPT function of $\mathcal L$ and coins independent of $k$, this gives \eqref{eqn:delta_u_comp_ind}, and \eqref{eqn:eff_compute} is its consequence for efficiently computable $g$. With an ideal decoder, the verdict of either detector on $x'$ is such a $g$: the issued codewords are $c_j=\sgn(x_jA^{\top})$, and every step of Algorithms~\ref{alg:rec}, \ref{alg:detect_simple} and~\ref{alg:detect} is an efficient function of $(\mathcal L,\delta,A)$. Applying \eqref{eqn:eff_compute} to the indicator that the detector outputs $\bot$ gives the last claim.
\end{proof}

In Lemmas~\ref{lem:good}--\ref{lem:second}, $A$ is replaced by $A'$ as in Lemma~\ref{lem:hidden} and the decoder is ideal.

\begin{lemma}[Good event]\label{lem:good}
Let $G$ be the event that the bound of Lemma~\ref{lem:signconc} holds, with this $\eta$, for every pair $(p,q)$ with $q\in\mathcal L$ and $p\in\{x'\}\cup\{y_\perp^{(j)}:j\ne1,\ y_\perp^{(j)}\ne0\}$, and that every two issued latents are at angle within $\pi\eta$ of $\pi/2$. Then $\Pr[G^c]\le\negl(\lambda)$.
\end{lemma}
\begin{proof}
The first requirement fails with probability $e^{-\Omega(\eta^2d)}$ per pair by Lemma~\ref{lem:signconc}, since $A'$ is independent of the configuration; the second is an efficiently checkable property of $\mathcal L$ that holds for Gaussian samples except with probability $e^{-\Omega(\eta^2d)}$ per pair, hence for $\mathcal L$ up to $\negl(\lambda)$ by Proposition~\ref{prop:pseudorandom}. By a union bound over $\mathrm{poly}(\lambda)$ pairs, $\Pr[G^c]\le\negl(\lambda)$.
\end{proof}

\begin{lemma}[First decode]\label{lem:first}
On $G$, the first decode returns an issued codeword $c_j$ and $\Rec_k$ reconstructs $x_j$. Either $\dist(x',x_j)\le r$, in which case $\Det_k$ accepts in line~3 of Algorithm~\ref{alg:detect_simple} and $\Det^{*}_k$ in line~1 of Algorithm~\ref{alg:detect}, or $j\ne1$ and $r<\angle(x',x_j)\le\theta+2\pi\eta$. If $r<\pi/4$, the second case cannot occur.
\end{lemma}
\begin{proof}
On $G$, $d_H(\sgn(x'A'^{\top}),c_1)\le(\theta/\pi+\eta)d<\tau d$, so the ideal decoder returns the closest issued codeword within $\tau d$, say $c_j$, and $\Rec_k$ reconstructs $x_j$. If $\dist(x',x_j)\le r$ (in particular if $j=1$, as $\dist(x',x_1)=\theta\le r$) the check passes. Otherwise $j\ne1$, and $d_H(\sgn(x'A'^{\top}),c_j)\le d_H(\sgn(x'A'^{\top}),c_1)$ gives, on $G$, $\angle(x',x_j)\le\theta+2\pi\eta$.

Now let $r<\pi/4$ and $j\ne1$. On $G$, $\angle(x_1,x_j)\ge\pi/2-\pi\eta$, so by the triangle inequality for angles and the choice of $\eta$,
$\angle(x',x_j)\ge\pi/2-\pi\eta-\theta\ge\pi/2-\pi\eta-r>r+2\pi\eta\ge\theta+2\pi\eta$,
which contradicts the bound above. Hence the second case cannot occur.
\end{proof}

\begin{lemma}[Second decode]\label{lem:second}
On $G$, if the first decode returns $c_j$ with $j\ne1$ and $r<\angle(x',x_j)\le\theta+2\pi\eta$, then the second decode returns $c_1$, $\Rec_k$ reconstructs $x_1$, and $\Det^{*}_k$ accepts in line~10 of Algorithm~\ref{alg:detect}.
\end{lemma}
\begin{proof}
Let $\beta:=\angle(x',x_j)$, so that $r<\beta\le\theta+2\pi\eta\le r+2\pi\eta$. Let $\hat x_1,\hat x_j,\hat x'$ be the unit vectors; on $G$, $|\langle\hat x_1,\hat x_j\rangle|\le\pi\eta$. Write $\hat x'=a\,\hat x_1+b\,\hat x_j+e$ with $e\perp\hat x_1,\hat x_j$. Then $a=\cos\theta+O(\eta)\ge\cos r-O(\eta)$, $b=\cos\beta+O(\eta)\ge\cos(r+2\pi\eta)-O(\eta)$, and $\norm e^2=1-a^2-b^2+O(\eta)\le1-2\cos^2(r+2\pi\eta)+C\eta$, so $\norm e\le\kappa(\eta)$. The second decode is run on $\sgn(y_\perp A'^{\top})$ with $y_\perp=y_\perp^{(j)}$, which is nonzero since $\beta>0$ and removes the $\hat x_j$ component exactly, so $y_\perp$ is a positive multiple of $v:=a\,\hat x_1+e+w$ with $\norm w=O(\eta)$, and $\norm{a\,\hat x_1+e}=\sqrt{a^2+\norm e^2}\le1+O(\eta)$. For any unit $u$ we therefore have $\cos\angle(y_\perp,u)=\langle a\,\hat x_1+e,u\rangle/\norm{a\,\hat x_1+e}+O(\eta)$, and since the denominator is at most $1+O(\eta)$, differences of such cosines are bounded below by differences of the numerators up to $O(\eta)$.
Angle $\varphi$ to $x_1$: the numerator is $a$, so $\cos\varphi\ge a-O(\eta)\ge\cos r-O(\eta)$. Since $r$ is a fixed constant, this gives $\varphi\le r+O(\eta)$ and, on $G$, $d_H(\sgn(y_\perp A'^{\top}),c_1)\le(\varphi/\pi+\eta)d<\tau d$ by the choice of $\eta$.
Angle to $x_j$: exactly $\pi/2$, so on $G$ the distance to $c_j$ is at least $(\tfrac12-\eta)d>\tau d$.
Angle $\psi_k$ to any other issued $x_k$: the numerator is $a\langle\hat x_1,\hat x_k\rangle+\langle e,\hat x_k\rangle\le\norm e+O(\eta)$, so
\[
\begin{split}
\cos\varphi-\cos\psi_k& \ge a-\norm e-O(\eta) \\
&\ge \cos r-\kappa(\eta)-C\eta\\
&> 2\pi\eta
\end{split}
\]
by the choice of $\eta$, and as $|\tfrac{d}{d\vartheta}\cos\vartheta|\le1$ this gives $\psi_k-\varphi>2\pi\eta$, i.e.\ on $G$, $d_H(\sgn(y_\perp A'^{\top}),c_k)\ge(\psi_k/\pi-\eta)d>(\varphi/\pi+\eta)d\ge d_H(\sgn(y_\perp A'^{\top}),c_1)$. Thus on $G$, $c_1$ is within $\tau d$ of $\sgn(y_\perp A'^{\top})$ and strictly closer to it than every other issued codeword, so the second decode returns $c_1$, $\Rec_k$ reconstructs $x_1$, and the check in line~10 of Algorithm~\ref{alg:detect}, $\dist(x',x_1)=\theta\le r$, passes.
\end{proof}

\begin{proof}[Proof of Proposition~\ref{prop:robust}]
By Lemma~\ref{lem:hidden} it suffices to bound the probability that the detector outputs $\bot$ on $x'$ after $A$ is replaced by $A'$. On $G$, Lemma~\ref{lem:first} shows that $\Det^{*}_k$ accepts at the first decode unless $j\ne1$ and $r<\angle(x',x_j)\le\theta+2\pi\eta$, and Lemma~\ref{lem:second} shows that it then accepts at the second decode. Hence $\Pr[\Det^{*}_k(x')=\bot]\le\Pr[G^c]+\negl(\lambda)\le\negl(\lambda)$ by Lemma~\ref{lem:good}, where the $\negl(\lambda)$ term accounts for replacing the PRC by an ideal one. If $r<\pi/4$, the exceptional case cannot occur by Lemma~\ref{lem:first}, so $\Det_k$ accepts on $G$ and the same bound holds for $\Det_k$.
\end{proof}

\end{document}